# Sand-shale Lithofacies Characterization with Machine Learning Using Well-logs and Seismic Post-Stack Attributes: Application to an underground thermal energy system in Utrecht

Stefan Carpentier[1,*], Majd Aldomaini[2], Liviu Matenco[2,3], Nemanja Krstekanić[2]

[1] GeoScience and Technology, Netherlands Organization for Applied Scientific Research (TNO)

[2] Utrecht University, Department of Earth Sciences, the Netherlands

[3] Doctoral School of Geology, University of Bucharest, Romania

[*] Corresponding author: stefan.carpentier@tno.nl

## Abstract

We have developed two supervised machine learning workflows for lithofacies and grain size prediction distribution, from well to lithofacies logs (“log2log”) and from post-stack seismic attributes to lithofacies and grain size logs (“seis2log”). Both workflows were tested for the shallow subsurface of the Utrecht Science Park (USP) in the central Netherlands, aiding the feasibility assessment of a High-Temperature Aquifer Thermal Energy Storage (HT-ATES) implementation within the ACCEL-UTES project. The target of the project is the 3rd subsurface aquifer (WVP), located in the Oosterhout Formation, which has a twofold structure consisting of the upper heterogeneous delta plain compartment (WVP-A) and a lower, sand-rich delta front compartment (WVP-B). For the log2log workflow, input logs Gamma Ray (GR), Spontaneous Potential (SP), Long-Normal Resistivity (LN), and Short-Normal Resistivity (SN) and target lithological description log are fed to an automated optimal neural network selection tool which picks the best designed tree-based or supervised neural network. For the seis2log workflow, we extracted three post-stack seismic attributes (inverted acoustic impedance, seismic envelope, and interval velocity) from nine reprocessed 2D seismic lines, using their spatial geometry to train two tree-based XGBoost classifiers with lithological descriptions from 18 shallow boreholes. Domain anchoring was applied to facilitate the borehole-to-seismic-scale gap, while class weighting enhances the detection of clay aquitards and rare lithologies. The cross-validation accuracy was in the order of 70-80% for both lithology and grain size. Blind well comparisons in non-training locations demonstrate that major lithological boundaries are sufficiently resolved. The prediction in cross-sections shows evidence of vertical zonation consistent with the regional stratigraphy, reproducing the two-fold structure and lateral compartmentalization of the 3rd WVP aquifer, most obviously across the main faults. Our results show that lithofacies prediction from seismic attributes-based machine learning is feasible in onshore shallow subsurface with limited borehole control, providing a spatially continuous complementary approach to borehole and seismic interpretation.

*Keywords*: seismic lithofacies prediction; machine learning; neural network classification; acoustic impedance inversion; HT-ATES; Utrecht Science Park.

# Introduction

High-Temperature Aquifer Thermal Energy Storage (HT-ATES) is an emerging technology for seasonally balancing heat supply and demand by storing excess heat in permeable geological formations (Fleuchaus et al., 2018; Bloemendal et al., 2015). The feasibility of HT-ATES is dependent on aquifer lithologies, their lateral continuity, grain-size distribution, and structural complexity, which together control well placement, hydraulic connectivity, and operational risk (e.g., Drijver et al., 2019; Dobson et al., 2025). In the Netherlands, HT-ATES projects typically target intermediate-depth (i.e., a few hundred meters deep) aquifers (e.g., Bloemendal et al., 2020; Oerlemans et al., 2022;), where subsurface geological models (e.g., the Digital Geological Model - DGM, or hydrogeological REGIS II, TNO-GDN, 2025a,b; Hummelman et al., 2019a,b) have low resolution and available data (e.g., Matenco & Beekman, 2023) is scarce or not of a high enough quality for a thorough aquifer assessment. Such so-called “white spots” in the Netherlands require data reprocessing and novel approaches to analysis and subsurface interpretations to characterize the feasibility of HT-ATES projects.

One such high-potential area with limited subsurface data is the Utrecht Science Park (USP) in the central Netherlands (Fig. 1), where the sand-dominated 3rd aquifer (WVP), located in the Oosterhout Formation at approximately 185–280 m below NAP (Auzemery et al., 2025; Krstekanić et al., 2026), was evaluated for HT-ATES within the ACCEL-UTES project (Topsector Energie, n.d.). This aquifer consists of two vertical compartments. The lower compartment is made of relatively homogeneous sand-rich delta-front (3rd WVP-B), and the upper one (3rd WVP-A) is more heterogeneous, with sand-clay intercalations, characteristic of a delta-plain depositional environment (Auzemery et al., 2025; Krstekanić et al., 2026). Furthermore, the aquifer is laterally offset by a series of normal faults, which affects its lateral continuity and compartmentalization and reduces reservoir property prediction at a distance from the boreholes. Another uncertainty for lateral aquifer characterization is the potential presence of the iron-potassium phyllosilicate mineral glauconite, which is found in varying concentrations within the Oosterhout Formation and can give a similar gamma-ray log response to clay-rich beds due to the elevated potassium (De Keijzer 2025).

In the wider USP area, 18 shallow boreholes (Fig.1b) penetrate the target aquifer to maximum depths of about 280 m, leaving significant uncertainty in understanding the lateral lithological variability. Reprocessed 2D seismic reflection data from the ACCEL-UTES project (Fig. 1b) provide broader lateral coverage but record acoustic properties rather than lithology directly. This gap can be bridged by supervised machine learning, which quantifies relationships between seismic attributes and lithological observations at well locations and applies them in reflection seismics. Boosted trees networks, such as Extreme Gradient Boosting (XGBoost, Chen and Guestrin, 2016) and Categorical Boosting (CatBoost, Prokhorenkova et al., 2019) are well suited because their regularized tree-based ensemble structure can handle small, imbalanced datasets (Fig. 2a). Similar approaches have been applied to synthetic cone penetration tests (CPT) predictions in offshore settings (Carpentier et al., 2021; Atkins et al., 2023) and to seismic lithofacies prediction using deep learning architectures (Meng et al., 2025), but applications to shallow onshore settings with limited borehole control remain rather limited. Furthermore, classic fully connected supervised (FCS) neural networks like Multi-Layer Perceptrons (MLP’s) are a proven workhorse with high predictive power in ‘tabular’ classification and regression tasks (Fig. 2b).

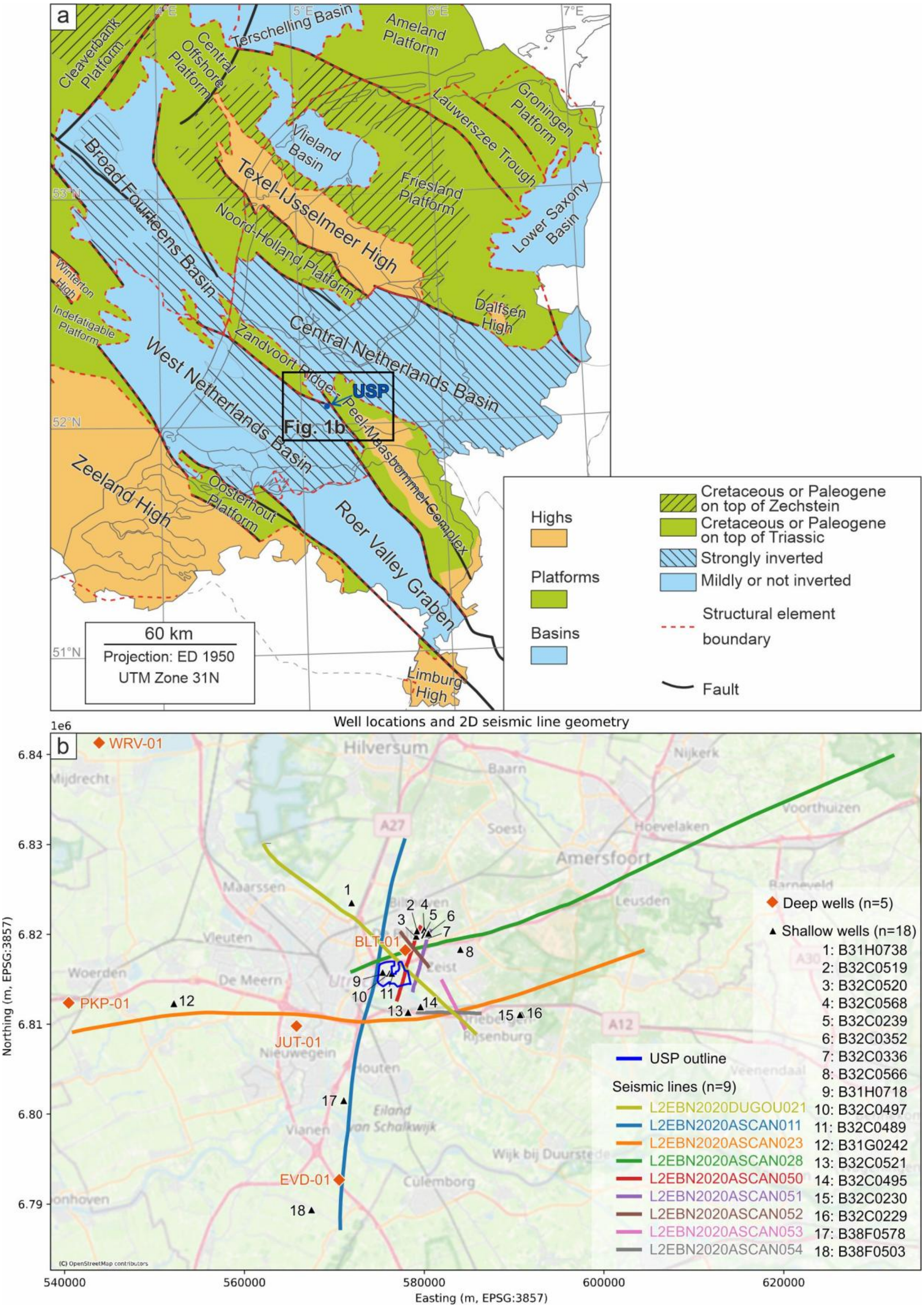

**Figure 1. a) Overview map of Utrecht Science Park (USP) study area. b) Well and seismic line locations in USP area. Well locations were chosen for having at least GR and SP logs, placed as much as possible along seismic lines. Most well locations were in the vicinity of the USP, with one notable exception being well B38F0503, making a good distant blind well test case. The USP is located around the position of key well B32C0489.**

The lateral uncertainty in lithofacies distribution, significant variability in clay and sand layer thicknesses at short distances observed in well logs and potential misinterpretation of only gamma-ray logs due to elevated glauconite context underline the importance of multiple-attribute integrated approaches for lithofacies characterization by machine learning approaches. We developed two supervised machine learning workflows for lithofacies and grain size prediction distribution, one from well logs to lithofacies logs (“log2log”) and one from post-stack seismic attributes to lithofacies and grain size logs (“seis2log”). They are applied in the Utrecht area, in the framework of an HT-ATES feasibility study at USP (Fig. 1; Aldomaini, 2026). The objectives are to identify an effective combination of well logs, seismic attributes and spatial features for boosted trees and neural network classification in a data-limited onshore setting, evaluate the effects of domain anchoring, class weighting, and spatial coordinates on prediction quality, and assess whether the predicted lithofacies distributions are both geologically consistent with the stratigraphic and structural framework and relevant for HT-ATES feasibility assessment.

# Geological Background

## *2.1 Regional Setting*

The study area is situated in the central Netherlands, in the area of the structural contact between the West Netherlands Basin (WNB) towards the southwest and the Central Netherlands Basin (CNB) towards the northeast (Fig. 1a; Kombrink et al., 2012). In terms of Triassic - Early Cretaceous evolution, this boundary is marked to the northeast by the presence of the Zandvoort Ridge and Peel-Maasbommel High (locally named the Zeist High), which controlled the coeval sedimentation pattern and subsequent fault reactivation in the Utrecht area (Auzemery et al., 2025; Krstekanić et al., 2026). The Utrecht University Science Park is located directly above this structural contact (Fig. 1), and its subsurface pre-Cenozoic geology reflects the contrasting tectonic and sedimentation histories of the WNB and CNB basin systems (Fig. 1a). Similar to many other parts of the North Sea extensional system onshore and offshore, both basins were affected by a Late Cretaceous - early Paleogene inversion driven by Alpine shortening events, with larger effects in the WNB (de Jager et al., 2025 and references therein). Post-dating the inversion, the entire area became part of the North Sea Cenozoic Basin, where the thicker sequence of upper Miocene - early Pleistocene deltaic and middle - late Pleistocene continental sedimentation (i.e., the Upper North Sea stratigraphic group) was dominantly affected by sea-level variations and, to a lesser extent, by the subsidence associated with the extension in the farther southwards situated Roer Valley Graben (Munsterman et al., 2025). In the area of Utrecht, the lateral facies changes were influenced by a number of NW-SE oriented normal faults, whose formation mechanisms are less clear, but likely driven by the same Roer Valley Graben extension (Cohen et al., 2002; Krstekanić et al., 2026).

## *2.2 Cenozoic Stratigraphy of the North Sea Supergroup and its Oosterhout and Maassluis Formations*

The North Sea Supergroup was deposited during the long-term Paleogene to Neogene thermal subsidence (Ziegler, 1990). It consists of predominantly clastic sediments deposited during a gradual transition from marine to deltaic and, ultimately, continental environments.

In the study area, the Lower and Middle North Sea Group sediments are relatively thin due to episodes of no deposition and erosion associated with Eocene-Oligocene inversion tectonics. The Upper North Sea Group is up to 500 m thick in the Utrecht area and consists of the Breda Subgroup, which is the deepest and made of marine sand and clay intercalations, the Oosterhout Formation made of shallow marine sands, followed by the Maassluis Formation containing near-coastal marine sand and a series of Quaternary continental formations (Van Adrichem Boogaert and Kouwe 1993-1997; TNO-GDN, 2024; Auzemery et al., 2025).

The base of the Oosterhout Formation is a regional erosional surface known as the Late Miocene Unconformity (e.g., Munsterman, 2020), whose location and geometry are still subject of debate in the Utrecht area because of laterally variable concentrations of glauconite (Munsterman et al. 2019). Here, the Oosterhout Fm. is generally composed of shallow marine grey-green glauconitic fine- to medium-grained sands (Wijnker et al. 2008), deposited during at least two full transgressive-regressive depositional cycles, with potentially several higher-order cycles (Auzemery et al., 2025; Krstekanić et al., 2026). The overlying Maassluis Fm. was deposited during the Late Pliocene and the Early Pleistocene in a near-coastal marine environment. Its thickness increases towards the northwest, up to approximately 250 m offshore (Jansen et al. 2004). Upwards, the Maassluis Fm. gradually transitions into continental, estuarine to fluvial sediments of the Peize Formation.

## *2.3 Local Geological Setting at Utrecht Science Park and 3rd WVP Aquifer*

Within the framework of the ACCEL-UTES project, the 3rd WVP aquifer, located at depths of about 180-280 meters below the surface of the Utrecht Science Park (USP), has been studied in detail to as a target for the implementation of the HT-ATES system Auzemery et al. 2025; Krstekanić et al. 2026). These studies, based on seismic re-interpretation and correlation with available well data redefined the position of the 3rd WVP to the Oosterhout Fm., instead of the Maassluis Fm., as thought previously (Auzemery et al., 2025).

The scarce well data indicate that the 3rd WVP is sealed by a thick and continuous clay layer, and that it has a twofold structure made of an upper sub-aquifer (3rd WVP-A) and a lower sub-aquifer (3rd WVP-B), separated by a laterally continuous clay layer. The deposition of the 3rd WVP-B took place in the delta front during a high-stand phase and is made of a relatively homogeneous sand bar, while the 3rd WVP-A reflects more heterogeneous deposition on the delta plain characterized by sand and clay layer intercalations, with variable thicknesses and lateral extent (Auzemery et al., 2025; Krstekanić et al., 2026). The overall thickness of the (sub-)aquifers gradually increases from SE to NW, consistent with the general NNW progradation direction of the Oosterhout deltaic system. Furthermore, the deposition and structure of the aquifer are influenced by the syn-sedimentary normal faults, which control an increase in the sedimentary thicknesses in their hanging walls and offset the aquifer. The largest offset in the studied area is along the Zeist Fault, which offsets the 3rd WVP by a few tens of meters.

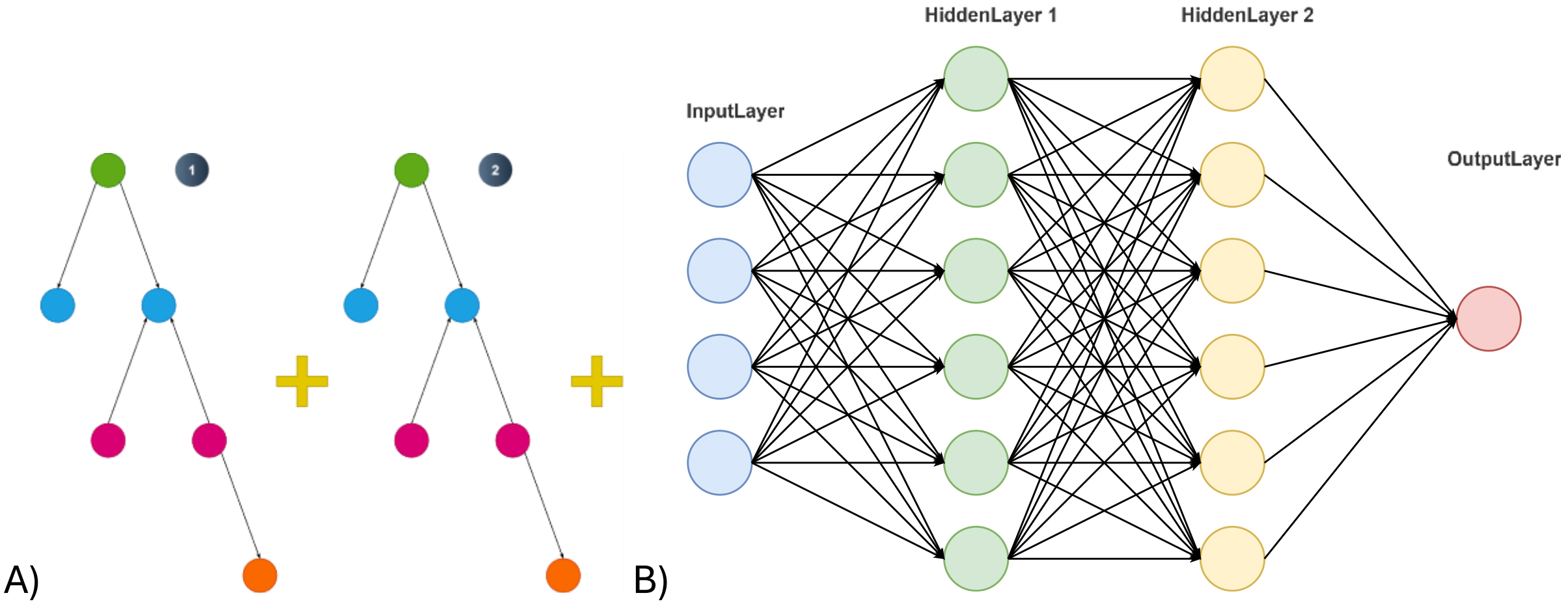

**Figure 2. a) Common boosted trees network. b) Structure of a common fully connected neural network (FCNN).**

# Method

## *3.1 Data*

The datasets for this study include wireline logs from deep exploration wells, lithological descriptions and logs from shallow boreholes, a benchmark labeled well-log and facies dataset from the ML2016 benchmark (Hall, 2016), two-dimensional post-stack seismic reflection data and interpreted geologic horizons and faults of this reflection seismic data by Auzemery et al. (2025) and Krstekanić et al. (2026). All data have a common vertical datum (Normaal Amsterdams Peil (NAP)), except for the ML2016 benchmark.

### *3.1.1 Well Log Data*

Three categories of well data were used for different purposes. Deep wells wireline log measurements were used for velocity-density relationships in acoustic impedance inversion. Shallow boreholes with added wireline logs and lithological descriptions were used as ground truth for machine learning training. The third category is the benchmark labeled well logs and facies logs supplied data for a benchmarking pilot.

Five deep wells (JUT-01, BLT-01, EVD-01, PKP-01 and WR V-01) were chosen for petrophysical analysis (Fig.1). Out of these, BLT-01 and JUT-01 are of special importance as the BLT-01 is closest deep well to USP area, whereas JUT-01 is in the south part of the area near Utrecht and has a rather complete log suite ranging from 300 m to more than 3400 m depth. JUT-01 has also been one of the most important calibration wells for the ACCEL-UTES project for seismic-well ties and stratigraphic interpretation (Auzemery et al. 2025) to ensure the consistency of the structural framework and the petrophysical analysis in our current study.

The main measurement type used from these wells is compressional sonic logs, recorded as interval transit time or DT in microseconds/foot, which gave a direct indication of velocities, related to either lithology, porosity, or fluid content. The sonic data was used to determine the compressional wave velocity and used for the application of Gardners relationship to estimate bulk density, where direct density measurements were unavailable. All the deep well data access was made by NLOG in LAS format and resampled to a consistent 0.1 m depth interval.

The second category consists of 18 shallow boreholes from the BRO database (Fig. 1). These were originally drilled for geotechnical investigation, groundwater monitoring and geological mapping campaigns. Their depths vary but reach approximately 280 m. Among these, B32C0489, located at USP, is deep enough to be considered the deepest borehole in the dataset, which provided performance parameters of the 3rd WVP aquifer and was used to characterize both the WVP-A and WVP-B sub-aquifers (Krstekanić et al. 2026). Additional USP wells B31H0718, B32C0497 and B32C0498 provided additional control within the project area. These shallow boreholes also contain well logs, of which Gamma Ray (GR), Spontaneous Potential (SP), Long-Normal Resistivity (LN), and Short-Normal Resistivity (SN) were selected as input logs. The lithological descriptions for all logs follow the classification standard Standaard Boor Beschrijvingsmethode (SBB; Bosch 2000), which was adopted at the start of this research. Each depth interval (recorded at 0.1 m height spacing) consists of a Hoofdgrondsoort (main lithology), and, in the case of sand in the intervals, also of a Zandmediaanklasse (sand median grain size class). These two attributes become the target for prediction for the seis2log machine learning model. For log2log, ‘Zandmediaanklasse’ was not a target. The log2log target lithological descriptions were simplified to two lithologies: sand and clay. All sands (coarse, medium, fine) and gravel were assigned to sand, whereas all clays, silts, peats and shells were assigned to clay.

For seis2log, each borehole was assigned to seismic lines within a distance of 2000 m. This threshold represents a balance between trying to maximize available data from the borehole for training and minimizing spatial mismatch between the borehole observations and values of the seismic attributes, especially due to the location of the target area, which is highly faulted. For boreholes in the range of multiple lines, assignment was made to all applicable lines. The nearest seismic trace for each borehole was picked by projecting borehole coordinates onto the seismic line.

As a third category, the log2log benchmark case study used the labeled ML2016 benchmark well-log and facies dataset. Each depth sample contains seven well-log measurements: Gamma ray (GR), Resistivity (ILD_log10), Photoelectric effect (PE), Neutron-density porosity difference (DeltaPHI), Average neutron-density porosity (PHIND), Non-marine/marine indicator (NM_M), and Relative position (RELPOS). Well identity and depth were retained to support well-based processing. Facies labels represented nine classes: 1) Non-marine sandstone (SS), 2) Non-marine coarse siltstone (CSiS), 3) Non-marine fine siltstone (FSiS), 4) Marine siltstone and shale (SiSh), 5) Mudstone (MS), 6) Wackestone (WS), 7) Dolomite (D), 8) Packstone-grainstone (PS), 9) Phylloid-algal bafflestone (BS).

### *3.1.2 Seismic Data*

The seismic reflection data were collected in the surveys performed in 2020 and 2022 by Energie Beheer Nederland (EBN), available via the Netherlands TNO NLOG portal. The lines were then reprocessed as part of the ACCEL-UTES project in order to better image the shallow subsurface (Auzemery et al. 2025; Krstekanić et al. 2026). Nine post stack time migrated lines were selected for their spatial coverage and intersection with available borehole control points (Fig.1). Four major lines are part of the main frame: ASCAN011, which trends NNE-SSW and bounds the area of interest from the western side; DUGOU021, which is another major line that trends NW-SE; ASCAN028 crosses the area in a NE-SW direction; and ASCAN023, which is located south of the potential target area and trends E-W. Five shorter but important lines complete the major frame: ASCAN050 and ASCAN051 have a NE-SW direction like ASCAN011; however, these cross the target area from the east side. ASCAN052 cuts through these lines in a NW-SE direction that is quite close to the trend in ASCAN053, which has a similar trend. Finally, there is ASCAN054, which follows the trend of ASCAN023 in the south-west part of the area. Because the area is very faulted, with significant displacements, an exact projection azimuth was necessary to ensure that the well projections would best represent the subsurface structure and be allocated properly on the seismic lines. Most of the lines were positioned at an geographical azimuth degree of 120deg from 0 degrees North, considering the dominant faults orientations in the area. Only DUGOU021, ASCAN052 and ASCAN053 were preserved orthogonally as their NW to SE trends already follow the fault strikes. ASCAN028 was interpreted to have an azimuth of 156deg because of its NE-SW trend and location. Together, these nine lines form quasi-three-dimensional coverages, which allow lithofacies variability to be examined in different directions. Depth conversion was based on a local velocity model, which was developed as part of the ACCEL-UTES project. It was built from part of the sonic well logs using a two-way travel time to true vertical depth parameterization optimized for the USP area (Auzemery et al. 2025). This model was preferred to the Velmod-4 regional velocity model because it offers better borehole seismic correlation in the 200-300 m range of the 3rd WVP aquifer. The depth-converted volumes range from the surface (0 m NAP) to a depth of about 1031 meters below NAP with a vertical sampling interval of 0.934 meters. The number of traces per line ranges from about 1,200 (shorter lines such as ASCAN052) to more than 16,000 (longer lines such as ASCAN023). Pre-stack time migration interval velocity volumes, which were derived during the depth conversion process, were obtained for each line. These are layer-by-layer propagation velocities derived from stacking velocities with well calibration. The interval velocity data are used for two purposes, both as input to the acoustic impedance inversion, as well as an independent attribute for the machine learning classification. The velocity volumes were presented with a larger vertical sampling interval of 1.874 m.

### *3.1.3 Stratigraphic interpretation in terms of geologic horizons and faults*

The sequence stratigraphic model set up by the ACCEL-UTES project (Auzemery et al. 2025; Krstekanić et al. 2026) identified six key stratigraphic horizons on all nine reprocessed seismic lines (Fig. 1), which, together, define the internal architecture of the deltaic system of the Oosterhout Formation and the geometry of the 3rd WVP aquifer. The shallowest is the Top Maassluis horizon (i.e., the base of the Quaternary continental deposits, which in is shallower than in the REGIS II model). The next deeper is the Top Oosterhout (equivalent to Top 3rd WVP-A), marking the top of the Pliocene deltaic system, followed by the Top TST2 (equivalent to Top 3rd WVP-B), which is the boundary between the delta plain deposits of the upper aquifer section (3rd WVP-A, which is made of a high-stand system tract) and the underlying delta front sands of the lower section (3rd WVP-B, corresponding to the transgressive system tract TST2 and high-stand system tract HST1). Beneath the Top TST2 is the top of HST1, which is followed by top of the transgressive system tract TST1 (equivalent to Base 3rd WVP-B), and lastly Top of the low stand system tract LST1 and the Late Miocene Unconformity, (i.e., Base Oosterhout LMU), where Oosterhout Formation deposits overlie and onlap the Breda Subgroup.

## *3.2 Seismic Attribute Generation*

Three main seismic attributes have been used as input features for the seis2log machine learning classification: seismic envelope, interval velocity and inverted acoustic impedance. The interpreted horizons were only used for quality control of the interval velocity model and were not incorporated as input attributes, mainly because horizons truncate against each other and not all horizons provide wall-to-wall coverage of the seismic traces.
Depth was also considered as a potential feature, but was ultimately excluded because depth has low correlation with shallow lithology. The depth-included predictions were no longer in line with the seismic stratigraphy and produced geologically inconsistent results with horizontal artifacts suggesting depth to be overriding the lithological signal from the seismic attributes. The choice of these attributes was based on the workflow as created by Atkins et al. (2023) in testing synthetic CPT prediction with Ultra-High Resolution Seismic (UHRS) data in the Dutch offshore, where three specific descriptors (envelope instantaneous amplitude, interval velocity, acoustic impedance, and depth), supplemented by interpretation of soil units and spatial coordinates, were found to be effective as CNN inputs in the prediction of geotechnical parameters. Depth was significantly important due to compaction processes in the CNN model. However, it plays a smaller role with sand and clay presence in this model. The present study adopts this attribute set but substitutes borehole lithological observations as training targets for the soil unit input and the CNN architecture with an XGBoost classifier, which is appropriate for the classification task and a smaller onshore training dataset.

### *3.2.1 Interval Velocity attribute*

Compressional interval velocity volumes in depth were already available with the seismic data with a 1.874 m sample interval, which was larger compared to the seismic data sampling with 0.934 m. A resampling of interval velocity traces towards seismic traces was designed by means of one-dimensional linear interpolation for each trace separately. Linear interpolation was selected because velocity changes gradually with depth over short intervals between samples, and the small ratio between input and output sample intervals does not justify more complicated schemes.

## *3.3 Density Estimation and Low-Frequency Model*

Acoustic impedance is the result of bulk density and the compressional wave velocity. Inversion of seismic data to acquire acoustic impedance requires estimation of density from available velocity information and building a low-frequency background model.

### *3.3.1 Gardner's Equation*

Compressional interval velocity is available following the procedure in the previous paragraph. Density, however, is only sparsely available; just some deeper wells in the vicinity of the USP study area have relatively shallow density information. For constructing density profiles and traces for the acoustic impedance low frequency model, we have to rely on values from literature and estimates using Gardner’s equation which are then calibrated against literature and the sparse observation from measured density in the close by deeper wells.

The relationship between seismic velocity and bulk density in sedimentary rocks established by (G. Gardner, L. Gardner, and Gregory A., 1974) involves bulk density, compressional wave velocity and empirically derived coefficients. The physical basis for this relationship is tied to the fact that both velocity and density are commonly related to porosity, cementation, and mineral composition. For instance, as sediment compacts with burial, porosity decreases, but both properties increase in a correlated fashion. For the present study, the relationship has been implemented as rho = 0.29 * V ^0.25, where V is in m/s and rho is in g/cm3.

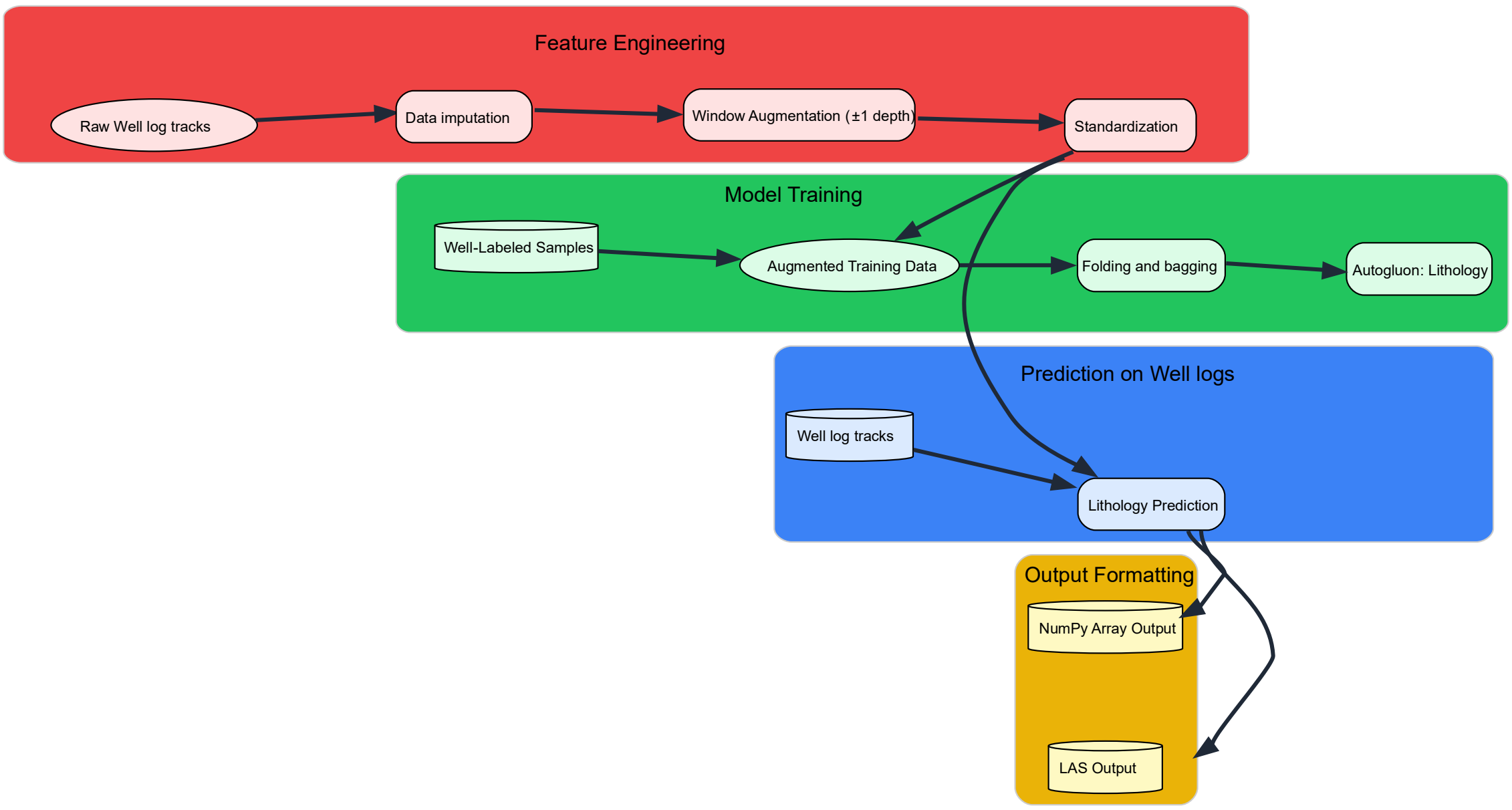

**Figure 3. Log2Log machine learning pipeline, from top to bottom. Pipeline is similar for XGBoost and Autogluon.**

### *3.3.2 Density from Well Logs and Interval Velocity*

Density curves were computed from sonic log measurements in the five deep wells for the validation of Gardner's equation application for the study area. The calculation was done in two steps: converting sonic transit time to velocity ($Vp = 304800/DT$, where Vp is in m/s and DT is in µs/ft), and then applying the Gardner equation. Different logging contractors use different mnemonics for the compressional sonic measurement (DT, DTC, DTCO, AC, SONIC), so a hierarchy of preferred curve names was used to make sure that the correct measurement was selected.

Following the calculation, well data was resampled to a uniform distance of 0.1 m and an average velocity-density profile was calculated from the five wells. The calculated densities indicate the increase with depth as expected; 1.8-2.1 g/cm3 in the shallow portion above 300 m rising to 2.2-2.4 g/cm3 in the more compacted zone. These ranges are consistent with the sparse density logs in the deep wells and published values on NLOG (TNO-GDN, 2025c) for similar lithologies for the North Sea Basin.

The Gardner equation was applied directly to the resampled interval velocity volumes, where density was obtained for each of the nine seismic lines. Quality control checks had determined that the values are all in the plausible range of 1.5 - 2.8 g/cm3.

The density volumes were combined with the interval velocity and seismic to obtain the acoustic impedance (AI = x V), where AI is Acoustic Impedance (m/s)(g/cm 3), is formation density (g/cm 3), and V is compressional wave velocity (m/s). This was computed trace-by-trace and sample-by-sample for each line, resulting in the low-frequency model for band-limited inversion. This model is needed because seismic data are band-limited, lacking frequencies typically lower than 8-15 Hz and higher than 60-80 Hz.

### *3.4 Acoustic Impedance Inversion*

Acoustic impedance describes the absolute property of each layer rather than the contrasts between layers measured by seismic reflections, making it more directly interpretable with regard to lithological differences.

The Band-Limited Impedance (BLIMP) method presents a computationally efficient method of the post-stack acoustic impedance estimation suitable for producing impedance volumes for subsequent attribute analysis (Ferguson and Margrave 1996). This procedure was also used by Atkins et al. (2023) for acoustic impedance calculation for the CPT workflow, where it was applied to process impedance from post-stack UHRS data in combination with interval velocity and soil-unit-based density models.

The technique is based on the convolutional modeling of the seismic trace. The reflection coefficient between two mediums at an interface is given in terms of the impedance contrast which can be inverted recursively given an initial impedance and a reflection coefficient series (Russell, 1988). However, simple recursive inversion of band-limited data produces impedance estimates that drift from true values due to missing low-frequency content.

The BLIMP algorithm solves this problem by incorporating the seismic frequency content together with the low-frequency information generated by the same code. The BLIMP workflow method follows a structure of initially breaking down the input impedance model into a linear trend and a residual, followed by summing up the seismic trace to estimate the reflectivity series. The frequency spectra of the low-frequency model and the integrated seismic trace are calculated, and linear parameter is determined to bring the power levels in the overlapping frequency range to be equal. The scaled seismic spectrum is then added to the low-pass model spectrum, and an inverse Fourier transform is employed to recover the linear trend and provide the output impedance.

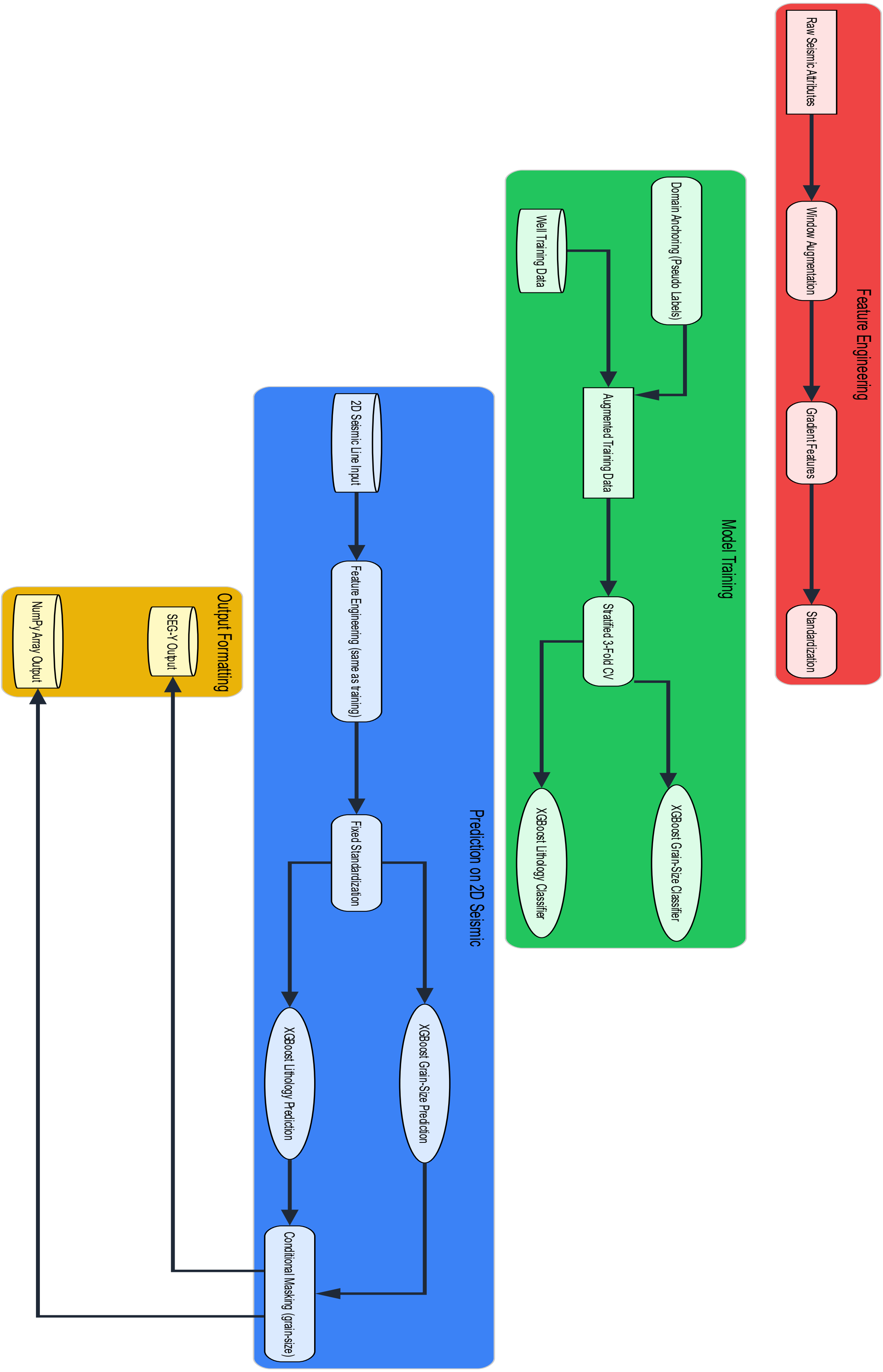

**Figure 4. Seis2Log machine learning pipeline, from top to bottom. The pipeline is optimised for XGBoost.**

## *3.5 Machine Learning Classification*

### *3.5.1 Training Data Preparation*

#### *3.5.1.1 Log2log*

In both workflows of log2log, namely the ML2016 benchmark and the USP Campus wells, available well logs were loaded from LAS files and separated into training/validation logs and into blind test holdout wells. The training/validation logs as well as test wells were concatenated into a tabular dataframe for the ML training and prediction. Input data log features underwent data imputation using the mean value per log of all training set wells. The target lithological descriptions were simplified to two lithologies: sand and shale. All sands (coarse, medium, fine) and gravel were assigned to sand, whereas all clays, silts, peats and shells were assigned to clay. Figure 3 shows the log2log machine learning pipeline.

#### *3.5.1.2 Seis2log*

Seismic attributes (inverted acoustic impedance, envelope, interval velocity) were extracted at the location of the 18 shallow boreholes by identifying the closest trace and reading attribute values of all depth samples. The trace identification was based on the well to trace mapping. One obstacle is the discrepancy of different vertical sampling; seismic attributes were at 0.934 m interval, while lithological labels were at 0.1 m. The seismic attributes were resampled to the finer grid in linear interpolation mode. This helps to increase the number of training samples without loss of smooth depth trends in the seismic data.

Additional features regarding the level of spatial information were added to each sample, X and Y coordinates and surface elevation with respect to NAP. Depth was not selected as an input for our training data because it was overriding the lithological signals and introduced multiple horizontal artifacts that were not following the seismic stratigraphy. These are constant for all samples from a given well, but are different from well to well, which might enable the classifier to account for lateral facies differences. Only the depth interval in which seismic characteristics and lithological labels overlap, was kept.

The SBB classification (Bosch 2000) was simplified by grouping similar categories into the following classes. Seven main lithology classes were defined for Hoofdgrondsoort; Sand-Medium, Sand-Fine, Sand-Coarse, Gravel, Clay, Peat, and Marl. For Zandmediaanklasse there were five classes defined: Unknown, Fine, Medium-Fine, Medium-Coarse and Coarse. Clay and non-sand samples were given the unique code (103) and masked as not applicable during grain size prediction. Figure 4 shows the seis2log machine learning pipeline.

### *3.5.2 Feature Engineering*

#### *3.5.2.1 Log2Log*

Following the method of Bestagini et al. (2017) for the well-log facies classification, a feature augmentation strategy based on the window-based concatenation and gradient computation was implemented. The base features include the three seismic attributes and three spatial features (X, Y, elevation). Window-based augmentation can expand feature vector in each sample by concatenating feature values of attributes in the neighboring depth samples. With N neighbors=1, each sample includes values at positions -1, 0, and +1 in the depth sequence, forming a sliding window of 3 samples that captures local vertical context.

The total number of elements of the augmented vector is 16 in total (four features in three window positions 12, plus 4 features for gradient features). Feature standardization (zero mean, unit variance) was used through the application of the StandardScaler from scikit-learn, with the same parameters used during prediction. While feature scaling is not a requirement of XGBoost using its tree-based structure, it was used as a precautionary measure and does not bring a negative impact on the results. An optional clipping procedure limits the values to physically plausible values in order to reduce the effect of outliers, which was not used in the final version of prediction as the outcome results made more geological sense without it.

Both scripts expanded the log measurements to represent local vertical context. For each sample, the feature vector included measurements from the sample and its immediate neighbors above and below within the same well. Zero padding was applied at well boundaries. The scripts also calculated a depth-normalized first difference for each input log; repeated depths were assigned a small denominator, and the final sample in each well was assigned a zero gradient. This produced 28 engineered features per benchmark sample and 16 per field sample.

Rows identified as zero-padded were removed from the training arrays. The benchmark validation path retained its validation rows after augmentation. In the explicit training helpers, features were normalized using a RobustScaler fit to the training subset, with the 25th and 75th percentiles defining the scaling range. In the field script, missing-value means were calculated before the held-out wells were excluded, which should be considered when interpreting the evaluation. Figure 3 shows the log2log machine learning pipeline.

#### *3.5.2.2 Seis2Log*

Following the same method as described above (Bestagini et al., 2017) for the well-log facies classification, the seismic attribute feature augmentation was done. The total number of elements of the augmented vector is 24 in total (six features in three window positions 18, plus 6 features for gradient features). Figure 4 shows the seis2log machine learning pipeline.

### *3.5.3 Neural Network architecture and model choices*

#### *3.5.3.1 XGBoost Classifier ML2016 benchmark winner ‘LAteam’ for well data log2log*

The currently best-ranked classification algorithm worldwide for well data log2log prediction is the so-called ‘LAteam’ solution, an optimized XGBoost (Extreme Gradient Boosting), which has shown good performance in a wide range of geoscientific classification tasks (T. Chen and Guestrin 2016). XGBoost builds an ensemble of decision trees one after another, where each tree is trained in order to fix the mistakes of previous trees (Fig. 2a). This algorithm contains regularization terms that penalize the complexity of the model, so that the risk of overfitting is less. It is particularly useful here, as the training dataset is quite small.
One classifier was created for Hoofdgrondsoort. It uses the multi:softprob objective and makes probability estimates for each class. Key hyperparameters: n estimators= 150, max depth= 3, learning rate= 0.12, min_child_weight=10, seed = 17, colsamplebytree= 0.9.

#### *3.5.3.2 Autogluon auto-ML algorithm defining optimum network for well data log2log*

In this study, we also evaluate AutoGluon TabularPredictor for automated tabular model training, with weighted F1 as the evaluation metric and the best_quality preset in the training helper. This enables comparisons among model families, including gradient-boosted trees, random forests, CatBoost, and tabular neural networks, as well as bagged models and weighted ensembles. The best-performing classification algorithms turn out to be CatBoost (Categorical Boosting) for the ML2016 benchmark dataset and NeuralNetTorch (a Multi-Layer Perceptron or MLP model, Fig. 2b) for the USP Campus well dataset.

##### *3.5.4.3 XGBoost Classifier customized and optimised for seismic data seis2log*

The classification for the seis2log algorithm is also XGBoost (T. Chen and Guestrin 2016). Here, two different classifiers were created, one for Hoofdgrondsoort and one for Zandmediaanklasse. They are independent targets, therefore there was a need to do separate training and prediction for them. Both use the multi:softprob objective and make probability estimates for each class. Key hyperparameters: n estimators= 300, max depth= 9, learning rate= 0.03, subsample= 0.9, colsamplebytree= 0.9. Figure 3 and 4 show the log2log and seis2log machine learning pipelines.

#### *3.5.5 Class Weighting and Domain Anchoring*

##### *3.5.5.1 Log2log*

No class weights are explicitly applied in the log2log machine learning because the lithofacies simplification toward binary sand-clay made the classes quite balanced. Thus, the pipeline described here should be treated as unweighted, rather than as a class-balanced training procedure.

Parameter search is primarily delegated to AutoGluon through its automated model-family training. The XGBoost parameters are fixed.

##### *3.5.5.2 Seis2Log*

The training data is very imbalanced: SandMedium contains 47% of samples and the minority classes less than 15% in total. Class weighting is a way to counter this by giving more weight to samples from minority classes while driving the training process, which increases the loss function penalty for their misclassifications.

Custom weights were created for both tasks. For the primary classification: Clay = 33, sand coarse = 7, sand medium = 3, sand fine = 2, all others =1. The reason for the large weight of clay is the significance of an accurate determination of aquitard formations. For grain size: Fine = 80, Coarse = 3 and all others = 1. The weight of Fine is high because it is so rare in the training data and meaningful for training low-permeability intervals. Weights are implemented via XGBoosts sample weight parameter and weights each sample based on which class it falls into.

The difficulty with using models derived from well data for seismic prediction is the domain shift between the two types of data. Well logs sample the formation at high vertical resolution adjacent to the borehole, whereas seismic attributes represent spatially averaged properties over the resolution cell. A model that is well trained may not be able to generalize effectively across the full seismic volume. A solution called domain anchoring addresses this problem by introducing pseudo-labeled seismic samples into train data. The procedure randomly selects N = 5,000 samples from this seismic volume, from each of which it extracts the attribute values, applies the same feature engineering pipeline used for the well training data samples and assigns labels according to the same principle of nearest-neighbor matching in scaled feature space. These pseudo-labeled samples are appended to those taken from the well-derived training set, creating an augmented dataset spanning both domains.

This approach assumes that points with similar attributes values represent similar lithologies regardless of domain. If the well and seismic domains are totally different, nearest-neighbor assignment may transfer labels inappropriately, potentially propagating biases rather than providing genuinely independent information.

### *3.5.6 Training and Cross Validation*

#### *3.5.6.1 Log2log*

The benchmark code constructs candidate LeavePGroupsOut splits by holding out two wells at a time, retaining only splits in which every facies class occurs in both the training and validation partitions. This is a grouped validation design intended to test transfer between wells.

The USP workflow uses held-out wells rather than a random row-wise split. Its active setting loads saved XGBoost and AutoGluon models, then evaluates predictions for B38F0503 and B32C0498.

#### *3.5.6.1 Seis2log*

Stratified three-fold cross-validation was performed to determine the model performance. The data are partitioned into 3 subsets with similar proportions of classes, and the model is trained three times using two folds for training and the other one for testing. Performance metrics: Classification accuracy and weighted F1 score (harmonic mean of precision and recall, weighted by the proportion of classes). Following cross-validation, final models were trained on the full data set to maximize the amount of information that can be learned.

### *3.5.7 Best-model selection, prediction, and post-processing*

#### *3.5.7.1 Log2log Prediction on blind test wells*

In the benchmark workflow, candidate models are ranked by weighted F1 and the first leaderboard entry is selected. The field workflow loads a saved predictor and follows the same leaderboard-based selection pattern. Both scripts also generate predictions with the fixed XGBoost pipeline for comparison.

Predictions are smoothed separately within each well using a median filter. The XGBoost helper uses a kernel size of 5; the AutoGluon prediction paths use a kernel size of 11. Filtered labels are rounded and clipped to the allowed label range. This post-processing is intended to reduce isolated depth-sample classifications while preserving longer vertical intervals.

There is a critical limitation in both final evaluation paths: the labeled held-out data are passed to the AutoGluon leaderboard before the best model is selected. Consequently, held-out labels influence model selection, and the resulting test scores are not an unbiased estimate from a fully untouched blind set. The reported scores below should therefore be described as script-reported aligned-core or held-out-well results, with this selection leakage disclosed.

#### *3.5.7.2 Seis2log Prediction on Full 2D Seismic Lines*

For each seismic line, the input attribute volumes are loaded, checked to have consistent dimensions, and processed trace-by-trace. The spatial features (X, Y, elevation) are fixed at zero during the prediction since the individual seismic traces do not include the features that have the coordinate information available for the training wells.
Feature augmentation and standardization follow the same procedures used during training. The edge effect at the top and bottom of traces are handled by padding with repeated values. The standardized features are sent to both classifiers, which returns predicted lithology and grain size.

Grain size predictions are only retained within the primary classifier of the predicted lithology or code for sand, where clay reads the non-applicable code and other non-sand lithologies are masked.

Predictions are compiled into 2D arrays and stored as a SEG-Y file with original trace headers retained so that it can be overlaid on seismic sections via interpretation software programs. The predictions are also stored as NumPy arrays for Python-based analysis. In Figure 3 and 4 the predicted output is shown in its context.

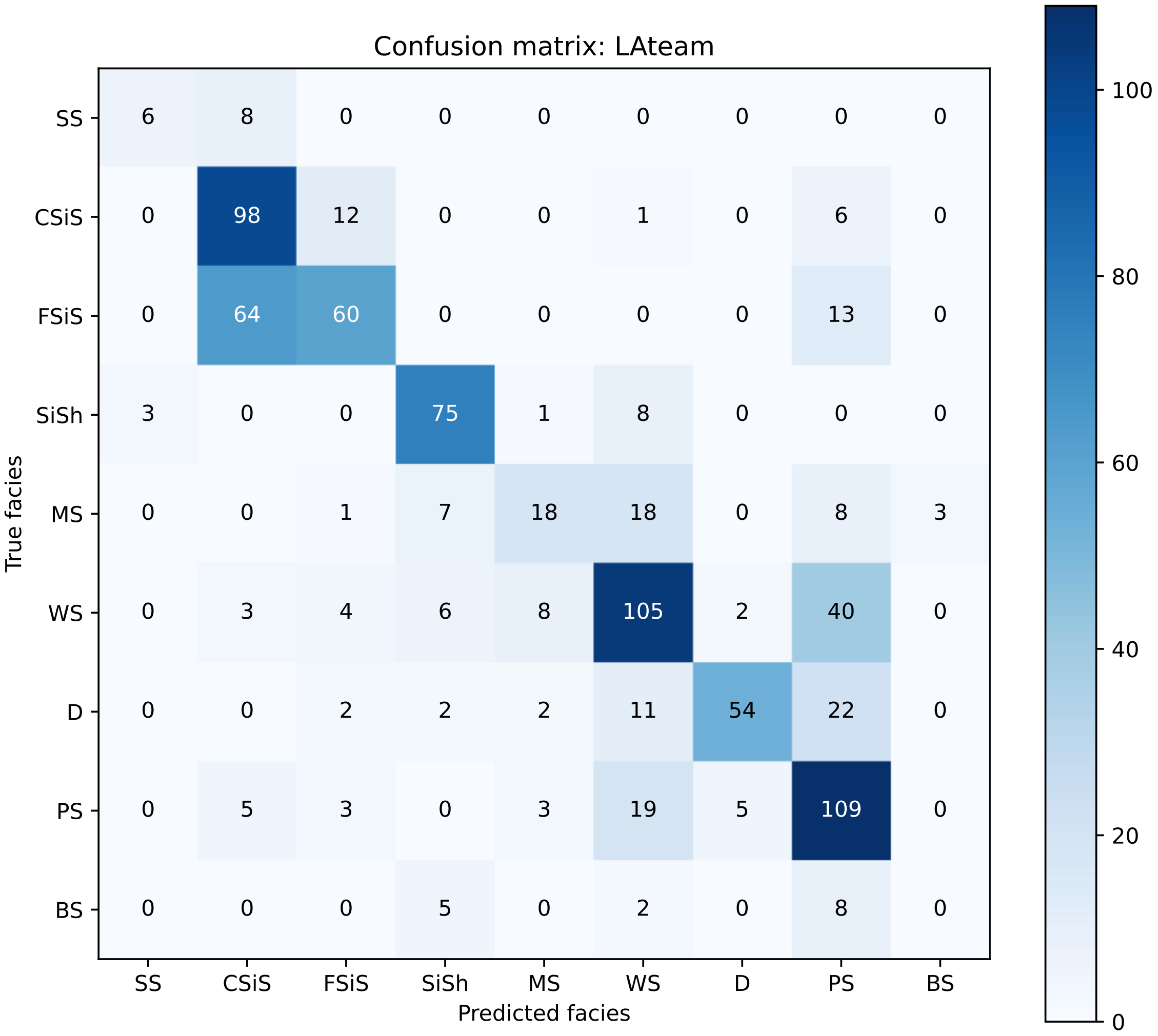

**Figure 5. Multiclass classification confusion matrix for ‘LAteam’ XGBoost network implementation on ML2016 ‘Stuart’ and ‘Crawford’ blind wells.**

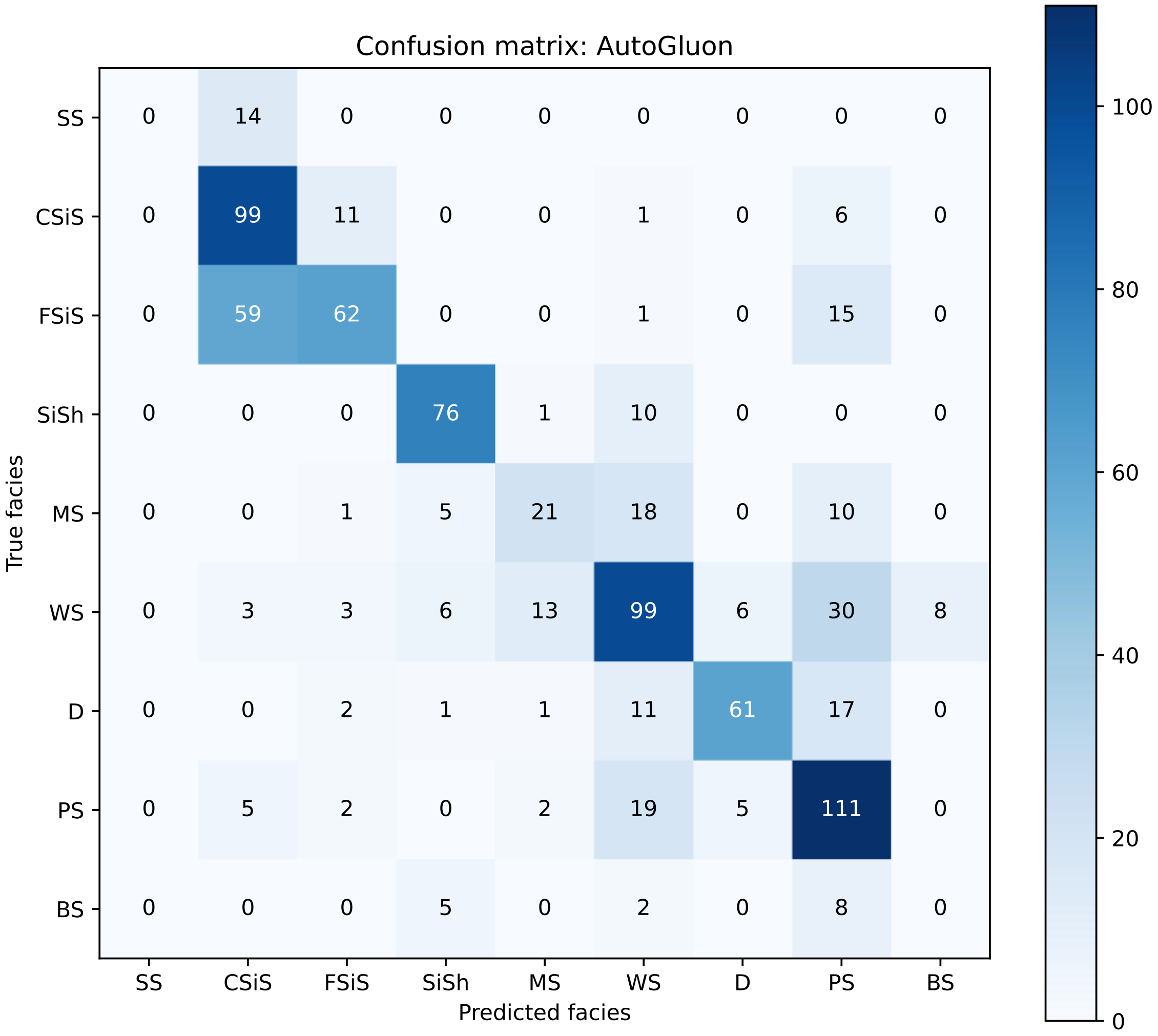

**Figure 6. Multiclass classification confusion matrix for ‘Autogluon’ CatBoost network implementation ML2016 ‘Stuart’ and ‘Crawford’ blind wells.**

| metric | value | classification_label | precision | recall | f1-score |
| --- | --- | --- | --- | --- | --- |
| f1_weighted | 0.621383 | | | | |
| accuracy | 0.63253 | | | | |
| balanced_accuracy | 0.539563 | | | | |
| | | 1 | 0.666667 | 0.428571 | 0.521739 |
| | | 2 | 0.550562 | 0.837607 | 0.664407 |
| | | 3 | 0.731707 | 0.437956 | 0.547945 |
| | | 4 | 0.789474 | 0.862069 | 0.824176 |
| | | 5 | 0.5625 | 0.327273 | 0.413793 |
| | | 6 | 0.640244 | 0.625 | 0.63253 |
| | | 7 | 0.885246 | 0.580645 | 0.701299 |
| | | 8 | 0.529126 | 0.756944 | 0.622857 |
| | | 9 | 0 | 0 | 0 |
| | | accuracy | 0.63253 | 0.63253 | 0.63253 |
| | | macro avg | 0.595058 | 0.539563 | 0.547638 |
| | | weighted avg | 0.650238 | 0.63253 | 0.621383 |

**Table 1. Multiclass classification report for ‘LAteam’ XGBoost network implementation ML2016 ‘Stuart’ and ‘Crawford’ blind wells.**

| metric | value | classification_label | precision | recall | f1-score |
|---|---|---|---|---|---|
| f1_weighted | 0.623915 | | | | |
| accuracy | 0.637349 | | | | |
| balanced_accuracy | 0.507791 | | | | |
| | | 1 | 0 | 0 | 0 |
| | | 2 | 0.55 | 0.846154 | 0.666667 |
| | | 3 | 0.765432 | 0.452555 | 0.568807 |
| | | 4 | 0.817204 | 0.873563 | 0.844444 |
| | | 5 | 0.552632 | 0.381818 | 0.451613 |
| | | 6 | 0.614907 | 0.589286 | 0.601824 |
| | | 7 | 0.847222 | 0.655914 | 0.739394 |
| | | 8 | 0.563452 | 0.770833 | 0.651026 |
| | | 9 | 0 | 0 | 0 |
| | | accuracy | 0.637349 | 0.637349 | 0.637349 |
| | | macro avg | 0.523428 | 0.507791 | 0.502642 |
| | | weighted avg | 0.6433 | 0.637349 | 0.623915 |

**Table 2. Multiclass classification report for ‘Autogluon’ CatBoost network implementation ML2016 ‘Stuart’ and ‘Crawford’ blind wells.**

| model | score_test | score_val | eval_metric | pred_time_test |
|---|---|---|---|---|
| CatBoost_BAG_L1 | 0.599033 | 0.780893 | f1_weighted | 0.116986 |
| CatBoost_r177_BAG_L1 | 0.587859 | 0.780093 | f1_weighted | 0.126878 |
| XGBoost_BAG_L1 | 0.575505 | 0.791859 | f1_weighted | 0.727218 |
| WeightedEnsemble_L2 | 0.572908 | 0.821707 | f1_weighted | 3.507132 |
| LightGBMXT_BAG_L1 | 0.569858 | 0.801206 | f1_weighted | 0.964949 |
| LightGBM_r131_BAG_L1 | 0.562785 | 0.801562 | f1_weighted | 1.50397 |
| ExtraTreesEntr_BAG_L1 | 0.560666 | 0.788535 | f1_weighted | 0.136206 |
| LightGBMLarge_BAG_L1 | 0.559417 | 0.795765 | f1_weighted | 0.775064 |
| RandomForestGini_BAG_L1 | 0.555059 | 0.784307 | f1_weighted | 0.157268 |
| LightGBM_BAG_L1 | 0.554269 | 0.803552 | f1_weighted | 0.488266 |
| RandomForestEntr_BAG_L1 | 0.552559 | 0.785217 | f1_weighted | 0.111888 |
| ExtraTreesGini_BAG_L1 | 0.543839 | 0.784673 | f1_weighted | 0.125155 |
| NeuralNetTorch_r79_BAG_L1 | 0.536358 | 0.803763 | f1_weighted | 0.134965 |
| NeuralNetTorch_BAG_L1 | 0.535191 | 0.790166 | f1_weighted | 0.116268 |
| NeuralNetFastAI_BAG_L1 | 0.534531 | 0.717246 | f1_weighted | 0.132663 |

**Table 3. Autogluon network performance report on ML2016 training set and ‘Stuart’ and ‘Crawford’ blind wells.**

# Results, performance metrics and Interpretations

## *4.1 Log2log model Performance and Feature Importance*

The log2log model performance metric in terms of misfit and error is measured by weighted F1, accuracy, balanced accuracy, per-class precision/recall/F1, and confusion matrices. In Tables 1 to 11 and Figures 5-12 these quantities are listed for three different blind well tests: the ML2016 benchmark, the USP ATES area and the distant blind well test.

For the ML2016 benchmark, the AutoGluon leaderboard reports an internal validation weighted F1 of 0.7809 for the winner network on the ML2016 benchmark: CatBoost_BAG_L1, the top entry when ranked on the labeled evaluation table. When applied to the Stuart + Crawford blind wells, the CatBoost solution scores just a bit better (F1 = 0.6239) than the until now best solution: XGBoost ‘LAteam’ solution (F1 = 0.6214). Figures 5, 6, 7 and 8 demonstrate this as well.

This is a very important result, because we demonstrate in this paper that not only can Autogluon do a fast, fully automated ML model selection, it also managed to beat the current world leading score, as Table 9 illustrates.

| Study and model | Weighted F1 | Accuracy | Balanced accuracy |
| --- | --- | --- | --- |
| Stuart + Crawford blind well, XGBoost | 0.6214 | 0.6325 | 0.5396 |
| Stuart + Crawford blind well, AutoGluon | 0.6239 | 0.6373 | 0.5078 |

Table 9. Comparison of performance of XGBoost and AutoGluon log2log networks on ML2016 blind wells.

For the applied study at USP, the Autogluon training reports an internal validation weighted F1 of 0.8053 for NeuralNetTorch_BAG_L1.

When applied to the USP B32C0486 blind well, the NeuralNetTorch solution scores just a bit better (F1 = 0.8907) than the until now best solution: XGBoost ‘LAteam’ solution (F1 = 0.8779). Table 10 illustrates this and Figures 9, 10 and 11 demonstrate this as well.

| Study and model | Weighted F1 | Accuracy | Balanced accuracy |
| --- | --- | --- | --- |
| USP B32C0486 blind well, XGBoost | 0.8779 | 0.8844 | 0.7359 |
| USP B32C0486 blind well, AutoGluon | 0.8907 | 0.8975 | 0.7534 |

Table 10. Comparison of performance of XGBoost and AutoGluon log2log networks on B32C0486 blind well.

When applied to the distant B38F0503 blind well, the NeuralNetTorch solution scores much better (F1 = 0.6730) than the until now best solution: XGBoost ‘LAteam’ solution (F1 = 0.4713). Tables 11 and Figure 12 show this, where the Autogluon NeuralNetTorch solution appears more generalized.

The distant B38F0503 blind well is about 25 kilometers away from the nearest USP training/validation well, which in this perspective makes the weighted F1 score of this well relatively good.

| Study and model | Weighted F1 | Accuracy | Balanced accuracy |
| --- | --- | --- | --- |
| distant B38F0503 blind well, XGBoost | 0.4713 | 0.4512 | 0.5091 |
| distant B38F0503 blind well, AutoGluon | 0.6730 | 0.6560 | 0.7295 |

Table 11. Comparison of performance of XGBoost and AutoGluon log2log networks on B38F0503 blind well.

## *4.2 Seismic Attributes and Model Performance*

### *4.2.1 Seis2log Seismic Attributes Results and Input Data*

A total of three input volumes were generated for each of the nine seismic lines in the attribute generation workflow. BLIMP acoustic impedance values vary from about 2,500 to 11,000 (m/s)(g/cm3), most of them in the range of 3,500 to 7,500 (m/s)(g/cm3) in the 0-500 m target range. Seismic envelope values are in the range from near zero up to about 25,000 in arbitrary units of amplitude with good responses for the major sequence boundaries. Interval velocity varies from 1,550 m/s in the shallowest sediments to above 3,200 m/s in the consolidated Neogene section. The merged dataset used for training contains around 104,000 samples across multiple lines at 0.1 m spacing from 18 BRO boreholes. The distribution of the classes was highly imbalanced as Sand-Medium dominates the sample set with 47% of the samples, followed by Sand-Coarse with 23% and Clay 22%, where the remaining classes (Sand-Fine, Gravel, Peat, and Marl) collectively account for less than 15%. The depth distribution is concentrated in the upper section from 0 to around 280 m only, implying the model receives most of the training information from the upper part of the sections only.

### *4.2.2 Seis2log Model Performance and Feature Importance*

The main lithology classifier (Hoofdgrondsoort) reached a mean accuracy of 0.71, with an F1 score of 0.717, based on three-class cross-validation of 103,988 augmented samples from 18 unique wells in 9 seismic lines. Sand-Coarse achieved the best performance per class (F1 = 0.84, recall = 0.87) followed by Sand-Medium (F1 = 0.71) and Clay (F1 = 0.67, recall = 0.99). Sand-Fine had F1 of 0.56 with misclassifications mostly towards Clay (37%) and Sand-Medium (12%). The minority classes, Gravel and Peat, were not well-resolved because of their low representation in the training data (0.5% and 0.2%, respectively). The most prominent confusion pattern is between sand sub-classes and Clay, which is coherent with the small thickness of interbedded sand-clay sequences in the deltaic deposits in the study area. The grain size classifier (Zandmediaanklasse) was the better-performing model, with a mean accuracy value of 0.78 and the weighted F1 was 0.77. Fine and Coarse sand were classified with a high degree of confidence (F1 = 0.81 and 0.85, respectively), and Medium-Coarse was the most difficult class to be classified (F1 = 0.54), with the highest degree of confusion being between the neighboring Fine (27%) and Coarse (31%) classes. Figures 13-21 display all seismic2log input features and predictions.

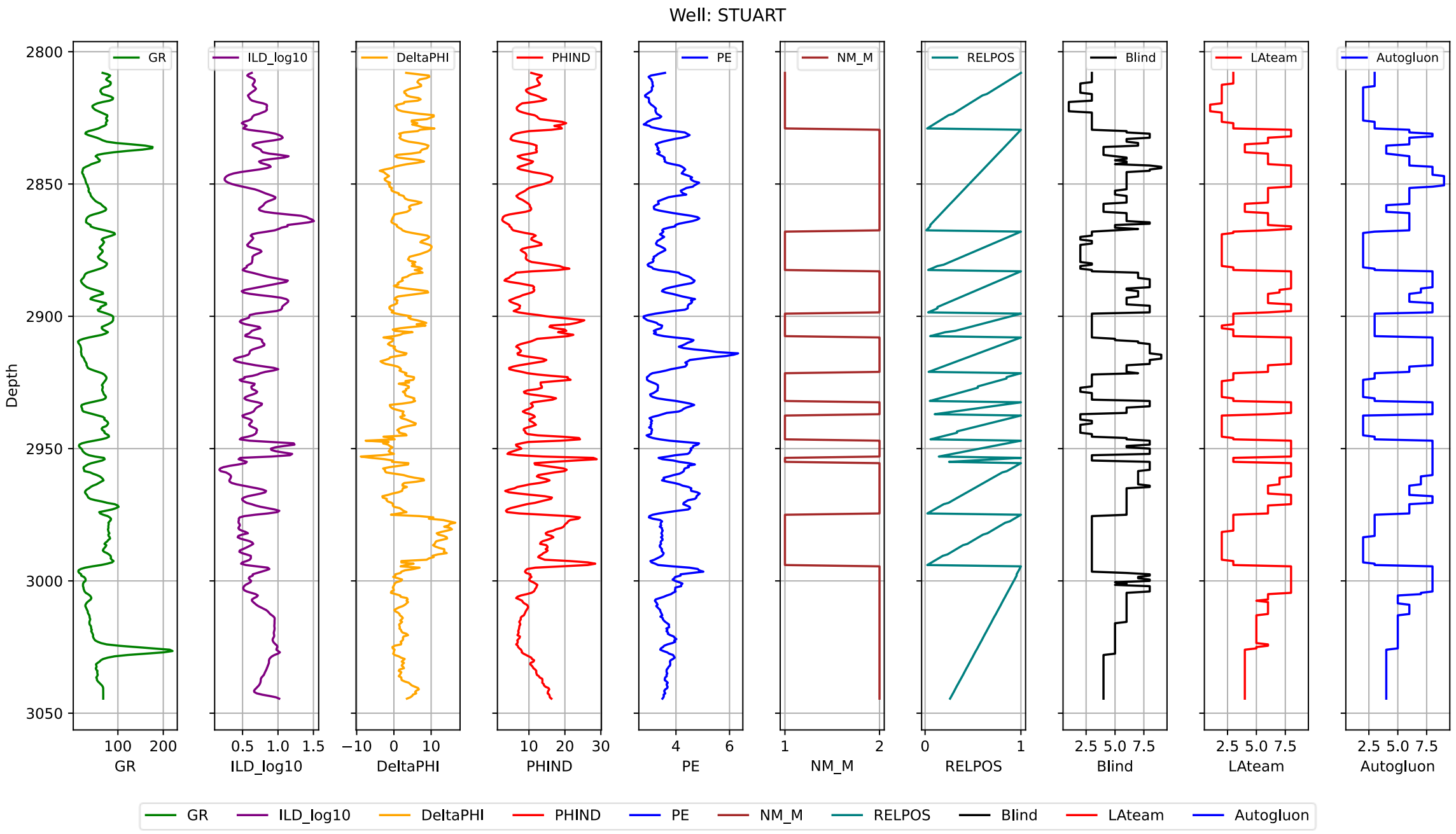

**Figure 7. Log2log network performance and log panels for ML2016 ‘Stuart’ blind well.**

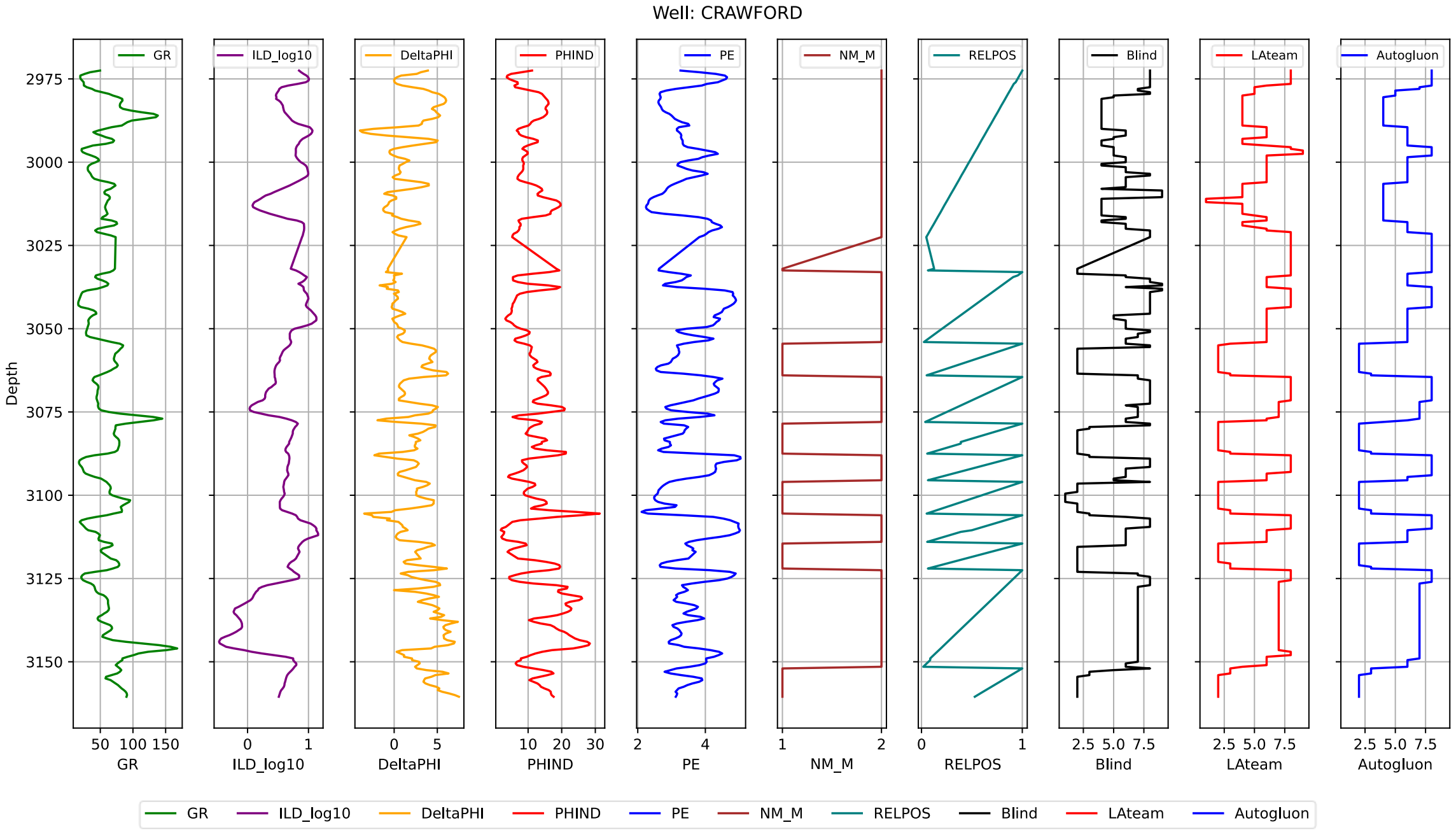

**Figure 8. Log2log network performance and log panels for ML2016 ‘Crawford’ blind well.**

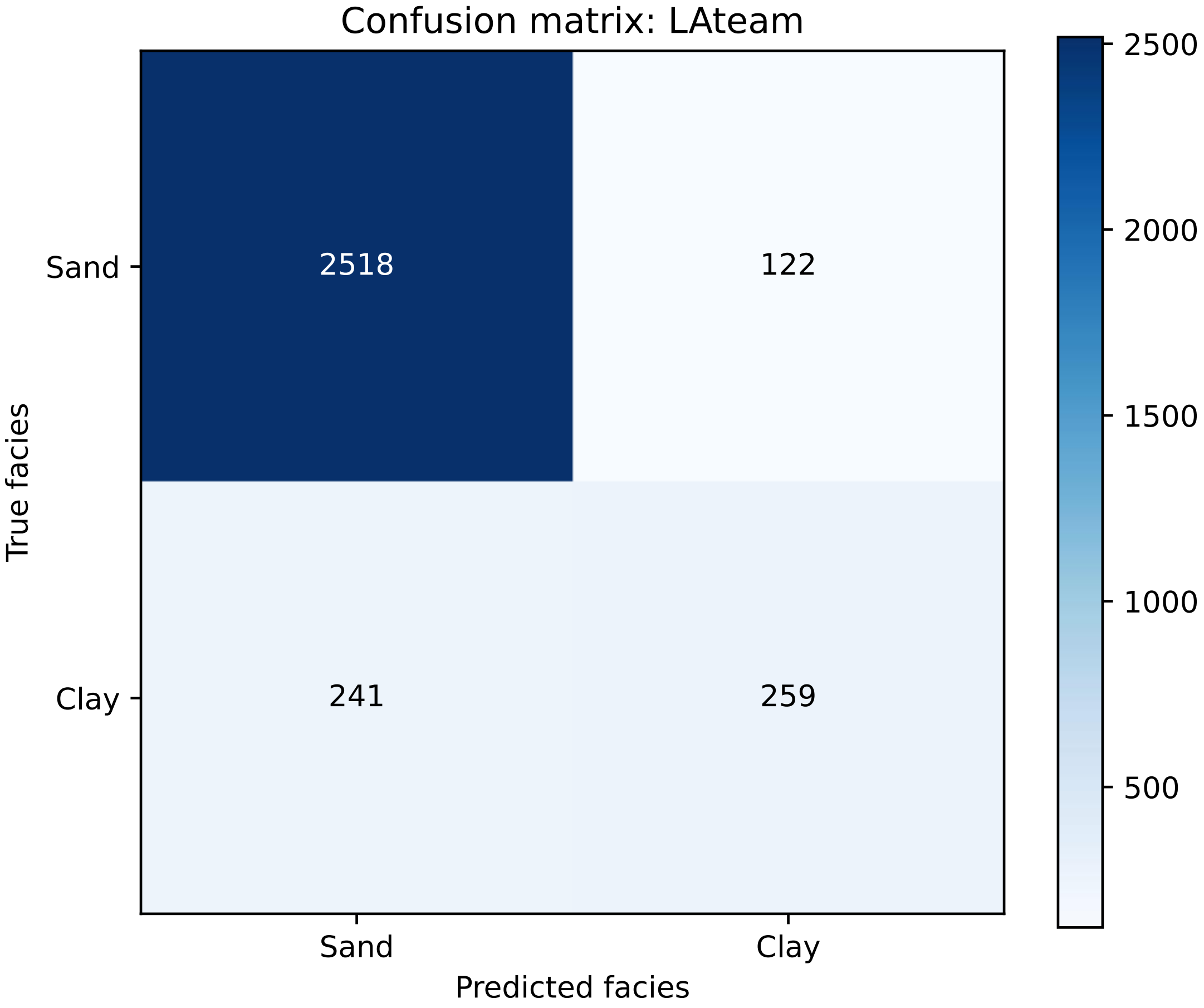

**Figure 9. Binary classification confusion matrix for ‘LAteam’ XGBoost network implementation on B32C0486 blind well.**

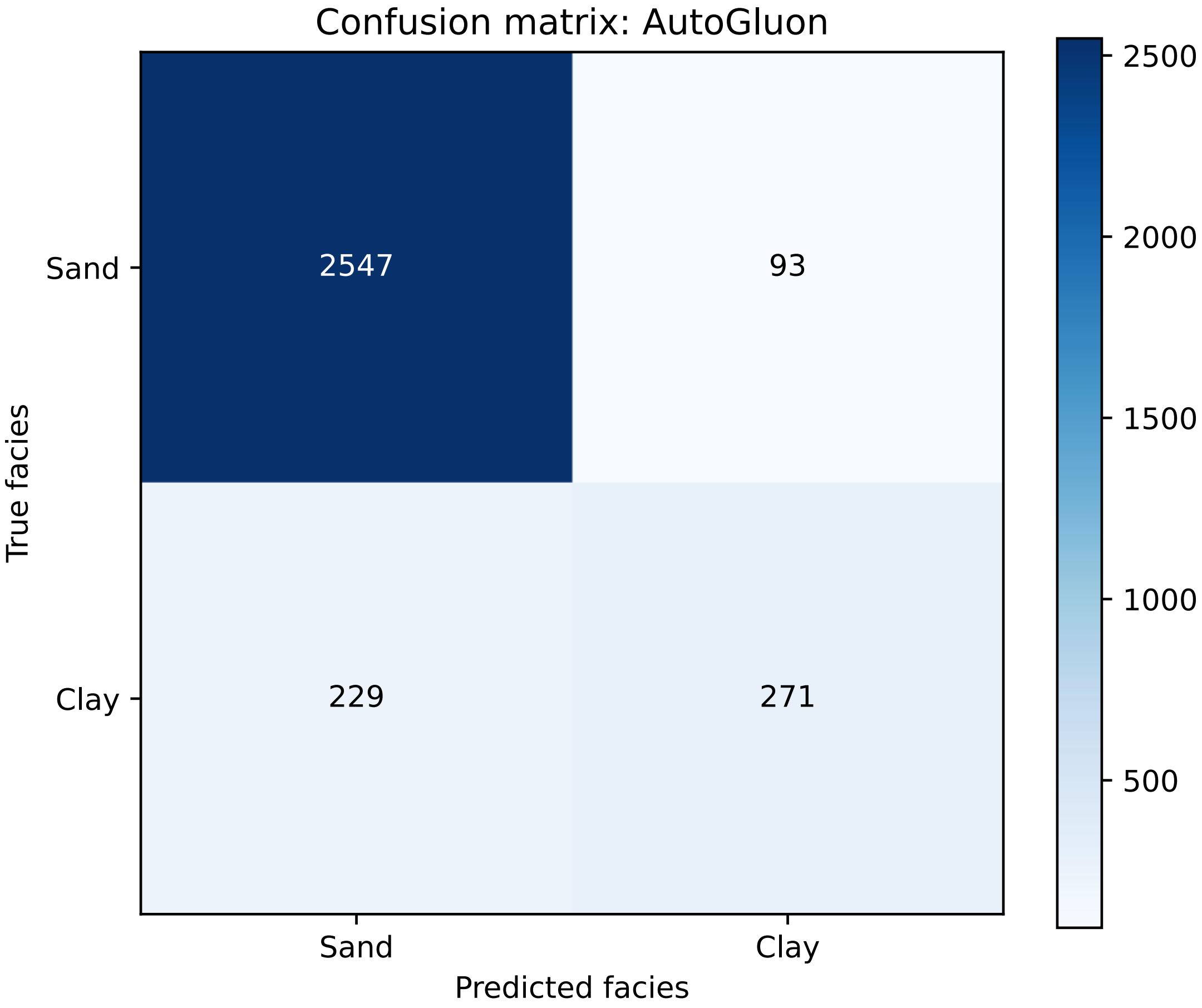

**Figure 10. Binary classification confusion matrix for ‘Autogluon’ NeuralNetworkTorch implementation on B32C0486 blind well.**

| metric | value | classification_label | precision | recall | f1-score |
| --- | --- | --- | --- | --- | --- |
| f1_weighted | 0.877861 | | | | |
| accuracy | 0.884395 | | | | |
| balanced_accuracy | 0.735894 | | | | |
| | | 0.0 | 0.91265 | 0.953788 | 0.932765 |
| | | 1.0 | 0.67979 | 0.518 | 0.587968 |
| | | accuracy | 0.884395 | 0.884395 | 0.884395 |
| | | macro avg | 0.79622 | 0.735894 | 0.760367 |
| | | weighted avg | 0.87557 | 0.884395 | 0.877861 |

**Table 4. Binary classification report for ‘LAteam’ XGBoost network implementation on B32C0486 blind well.**

| metric | value | classification_label | precision | recall | f1-score |
|---|---|---|---|---|---|
| f1_weighted | 0.890669 | | | | |
| accuracy | 0.897452 | | | | |
| balanced_accuracy | 0.753386 | | | | |
| | | 0.0 | 0.917507 | 0.964773 | 0.940547 |
| | | 1.0 | 0.744505 | 0.542 | 0.627315 |
| | | accuracy | 0.897452 | 0.897452 | 0.897452 |
| | | macro avg | 0.831006 | 0.753386 | 0.783931 |
| | | weighted avg | 0.889959 | 0.897452 | 0.890669 |

**Table 5. Binary classification report for ‘Autogluon’ NeuralNetworkTorch implementation on B32C0486 blind well.**

| model | score_test | score_val | eval_metric | pred_time_test |
|---|---|---|---|---|
| NeuralNetTorch_BAG_L1 | 0.888594 | 0.805305 | f1_weighted | 0.190148 |
| ExtraTreesGini_BAG_L1 | 0.865093 | 0.973587 | f1_weighted | 0.144182 |
| ExtraTreesEntr_BAG_L1 | 0.863406 | 0.973667 | f1_weighted | 0.157558 |
| RandomForestGini_BAG_L1 | 0.860984 | 0.972607 | f1_weighted | 0.159963 |
| RandomForestEntr_BAG_L1 | 0.860275 | 0.973793 | f1_weighted | 0.088453 |
| WeightedEnsemble_L2 | 0.856802 | 0.976096 | f1_weighted | 0.825636 |
| LightGBM_r131_BAG_L2 | 0.855068 | 0.980951 | f1_weighted | 3.295958 |
| NeuralNetFastAI_BAG_L1 | 0.855045 | 0.89336 | f1_weighted | 0.334996 |
| LightGBM_BAG_L2 | 0.852735 | 0.981243 | f1_weighted | 3.28231 |
| LightGBMLarge_BAG_L2 | 0.852025 | 0.980546 | f1_weighted | 3.331055 |
| LightGBMXT_BAG_L1 | 0.851404 | 0.965626 | f1_weighted | 1.184985 |
| CatBoost_BAG_L1 | 0.8507 | 0.967896 | f1_weighted | 0.309691 |
| RandomForestGini_BAG_L2 | 0.850591 | 0.97986 | f1_weighted | 3.372913 |
| XGBoost_BAG_L1 | 0.850541 | 0.962951 | f1_weighted | 0.250832 |
| NeuralNetTorch_r79_BAG_L2 | 0.849722 | 0.980305 | f1_weighted | 3.576239 |
| ExtraTreesEntr_BAG_L2 | 0.849656 | 0.980406 | f1_weighted | 3.33638 |
| ExtraTreesGini_BAG_L2 | 0.849656 | 0.98003 | f1_weighted | 3.354259 |
| RandomForestEntr_BAG_L2 | 0.849246 | 0.979913 | f1_weighted | 3.344501 |
| LightGBMXT_BAG_L2 | 0.849186 | 0.980991 | f1_weighted | 3.311478 |
| XGBoost_BAG_L2 | 0.848091 | 0.981043 | f1_weighted | 3.345078 |
| CatBoost_r177_BAG_L2 | 0.846955 | 0.980503 | f1_weighted | 3.287619 |
| NeuralNetFastAI_BAG_L2 | 0.845375 | 0.981945 | f1_weighted | 3.56432 |
| WeightedEnsemble_L3 | 0.845375 | 0.981945 | f1_weighted | 3.566268 |
| CatBoost_BAG_L2 | 0.844135 | 0.980172 | f1_weighted | 3.292972 |
| NeuralNetTorch_BAG_L2 | 0.841749 | 0.979192 | f1_weighted | 3.510325 |
| LightGBM_BAG_L1 | 0.837515 | 0.97346 | f1_weighted | 0.431883 |

**Table 6. Autogluon network performance report on USP training set and B32C0486 blind well.**

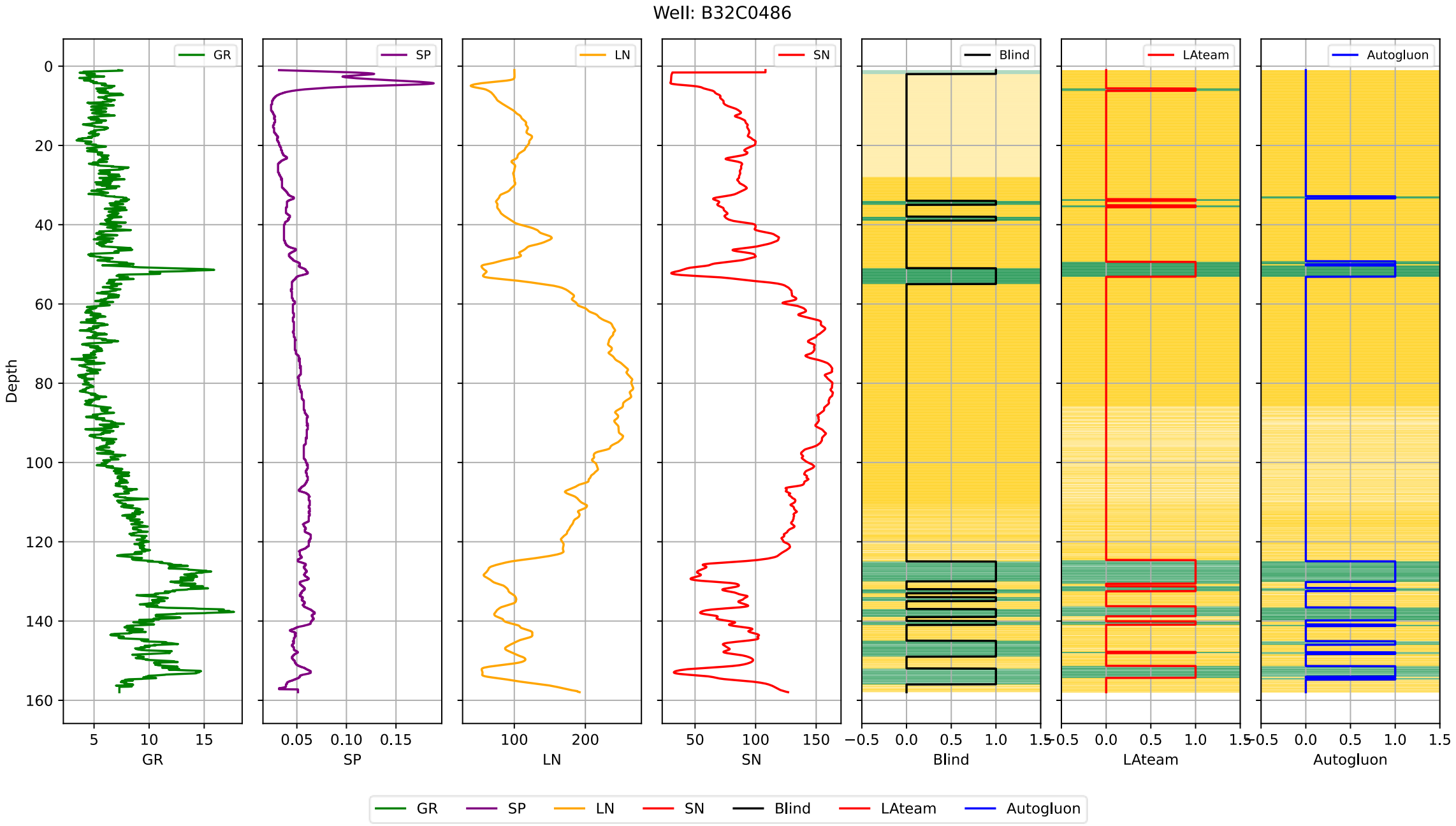

**Figure 11. Log2log network performance and log panels for USP B32C0486 blind well.**

| metric | value | classification_label | precision | recall | f1-score | support |
|---|---|---|---|---|---|---|
| f1_weighted | 0.4712589430213234 | | | | | |
| accuracy | 0.4512 | | | | | |
| balanced_accuracy | 0.5091469777463697 | | | | | |
| | | 0.0 | 0.74 | 0.38 | 0.50 | 1817 |
| | | 1.0 | 0.28 | 0.64 | 0.39 | 683 |
| | | accuracy | 0.45 | 0.45 | 0.45 | 0.45 |
| | | macro avg | 0.51 | 0.51 | 0.51 | 2500 |
| | | weighted avg | 0.61 | 0.45 | 0.47 | 2500 |

**Table 7. Binary classification report for ‘LAteam’ XGBoost network implementation on B38C0503 blind well.**

| metric | value | classification_label | precision | recall | f1-score | support |
|---|---|---|---|---|---|---|
| f1_weighted | 0.6730225701409572 | | | | | |
| accuracy | 0.656 | | | | | |
| balanced_accuracy | 0.7295366439137123 | | | | | |
| | | 0.0 | 0.93 | 0.57 | 0.71 | 1817 |
| | | 1.0 | 0.44 | 0.89 | 0.59 | 683 |
| | | accuracy | 0.66 | 0.66 | 0.66 | 0.66 |
| | | macro avg | 0.68 | 0.73 | 0.65 | 2500 |
| | | weighted avg | 0.80 | 0.66 | 0.67 | 2500 |

**Table 8. Binary classification report for ‘Autogluon’ NeuralNetworkTorch implementation on B38C0503 blind well.**

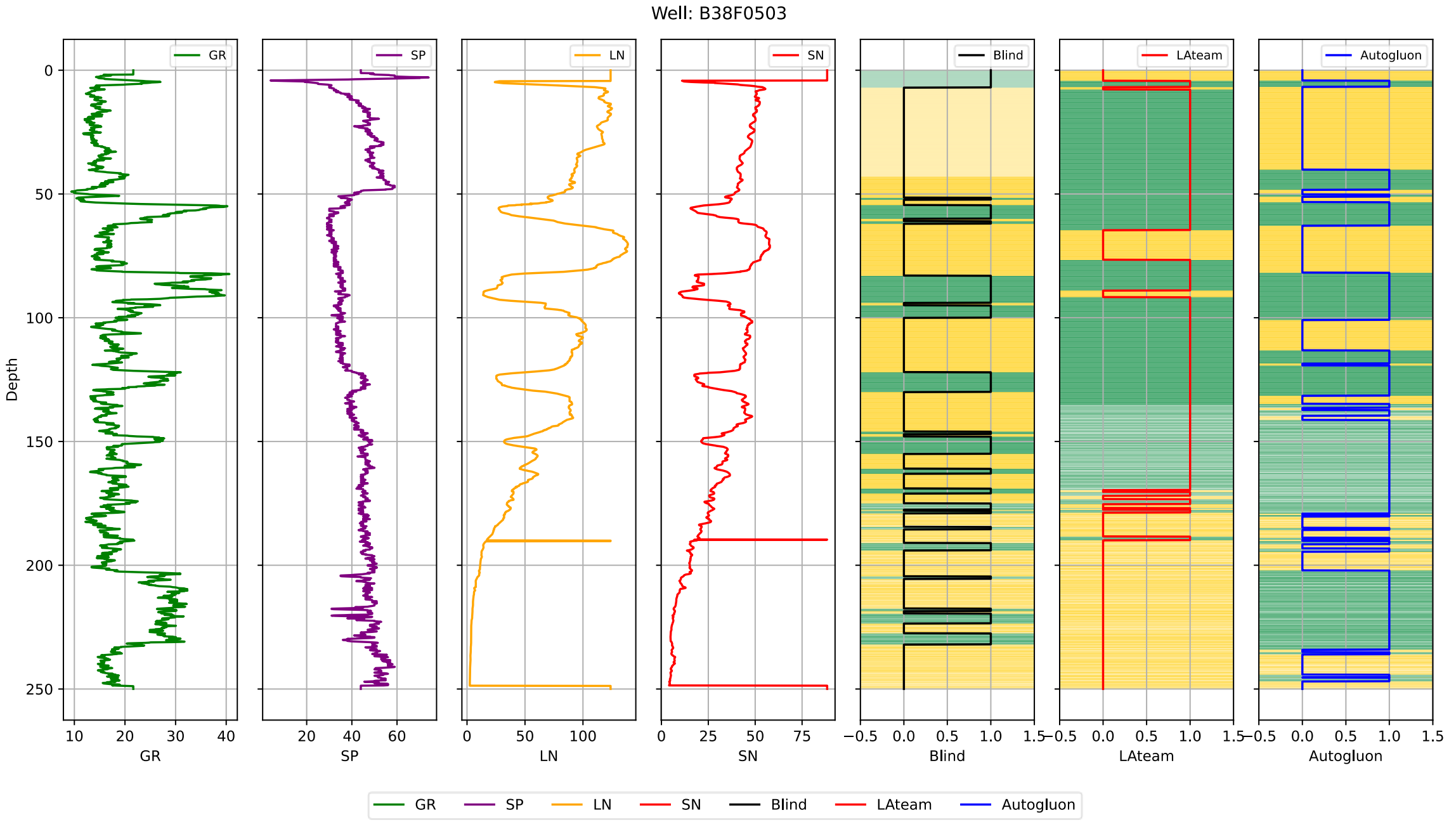

**Figure 12. Log2log network performance and log panels for distant B38F0503 blind well.**

## *4.3 Lithofacies Prediction Vertical Zonation*

### *4.3.1 Shallow Section (0-200 m): Quaternary Heterogeneity*

In this section 4.3 we evaluate and interpret the lithology and grainsize predictions from the seis2log method. Rather than discussing all individual seismic lines (Figure1, Figures 13-21), we will describe the general observations valid for all predicted lines.

The top 200 m interval shows an almost uniformly consistent alternation between Sand-Coarse and Clay. However, the predictions in the shallowest 60 to 80 m are considered to be less reliable. The geology that should be expected in this interval is mainly coarse sand of fluvial and glacio-fluvial origin, grading downwards to a more clay-rich section interbedded with medium and locally fine sands (Busschers et al. 2007). Below approximately 80 m, the predictions become more consistent with the expected stratigraphy. On ASCAN011 and ASCAN023 (Figures 13,14), the interval starting at about 80 and ending at about 200 m represents a complex mosaic of fractions of sand alternated with clay-rich intervals, typical for the interbedded fluvial, glacial and marine deposits in middle Quaternary. However, on ASCAN050 (Figure 16), this interval is much more dominated by clay than on the longer lines. The lateral scale of facies change below 80 m, and is overall consistent with the expected dimensions of fluvial channel belts and associated depositional bodies.

### *4.3.2 Target Interval (185-280 m): 3rd WVP Aquifer*

The most important depth interval for the ACCEL-UTES project is between the horizons Top Oosterhout (Top 3rd WVP-A) and Top TST1 (Base 3rd WVP-B), which is at 185-280 m below NAP. The predictions within these intervals have a two-fold character that is broadly consistent with the ACCEL-UTES sequence stratigraphic framework.
In the upper part of it (3rd WVP-A, corresponding to HST2 systems tracts), predictions show alternation of sand and clay. On ASCAN011, between traces 3000 and 4000 (Figure 13), a dense cluster of wells shows that the model correctly reproduces the clay rich interbedded character of this interval (Figure 22). The same line captures the transition between interbedded sand and clays to a more dominant sandy interval between trace 6500-8000 where the main area of interest is located. Similarly, located on ASCAN023 (Figure 14) between traces 9000 and 10000, predictions represent the laterally variable lithology of the delta plain deposits that characterize WVP-A. This heterogeneity is consistent with the interpretation by Auzemery et al. (2025) that the 3rd WVP-A belongs to the delta plain depositional environments with less predictable lithologies that exhibit significant differences in sand and clay thickness even between closely spaced wells such as B31H0718 and B32C0489.

In the lower part (3rd WVP-B, which corresponds to TST2 and mostly to HST1), the predictions are sand with less clay content but more laterally continuous. In the case of ASCAN011 and DUGOU021 (Figure 21), the period between Top HST1 and Top TST1 horizons is dominated by sand in agreement with the sand-rich delta front sediments. The regionally continuous clay layer that divides WVP-A and WVP-B, which is a key feature for aquifer characterization, appears in the predictions in the form of the Clay occurrences at depths broadly consistent with the Top TST2 (Top 3rd WVP-B) horizon on multiple lines. However, the predicted clay layer is laterally discontinuous at many locations, which may be because of either genuine lateral variation, poor seismic resolution, or inaccurate prediction.

Below a depth of about 600 m (on all lines), predictions become almost uniformly sand-medium with limited coarse-sand content. Although the lower part of the Oosterhout Formationand Breda Subgroup have similar predominant marine sand and probably share some similar acoustic properties, the prediction shows a transition from coars marine sediments to medium-coarse marine sediments, which can be discriminated biostratigraphically for confirmation.

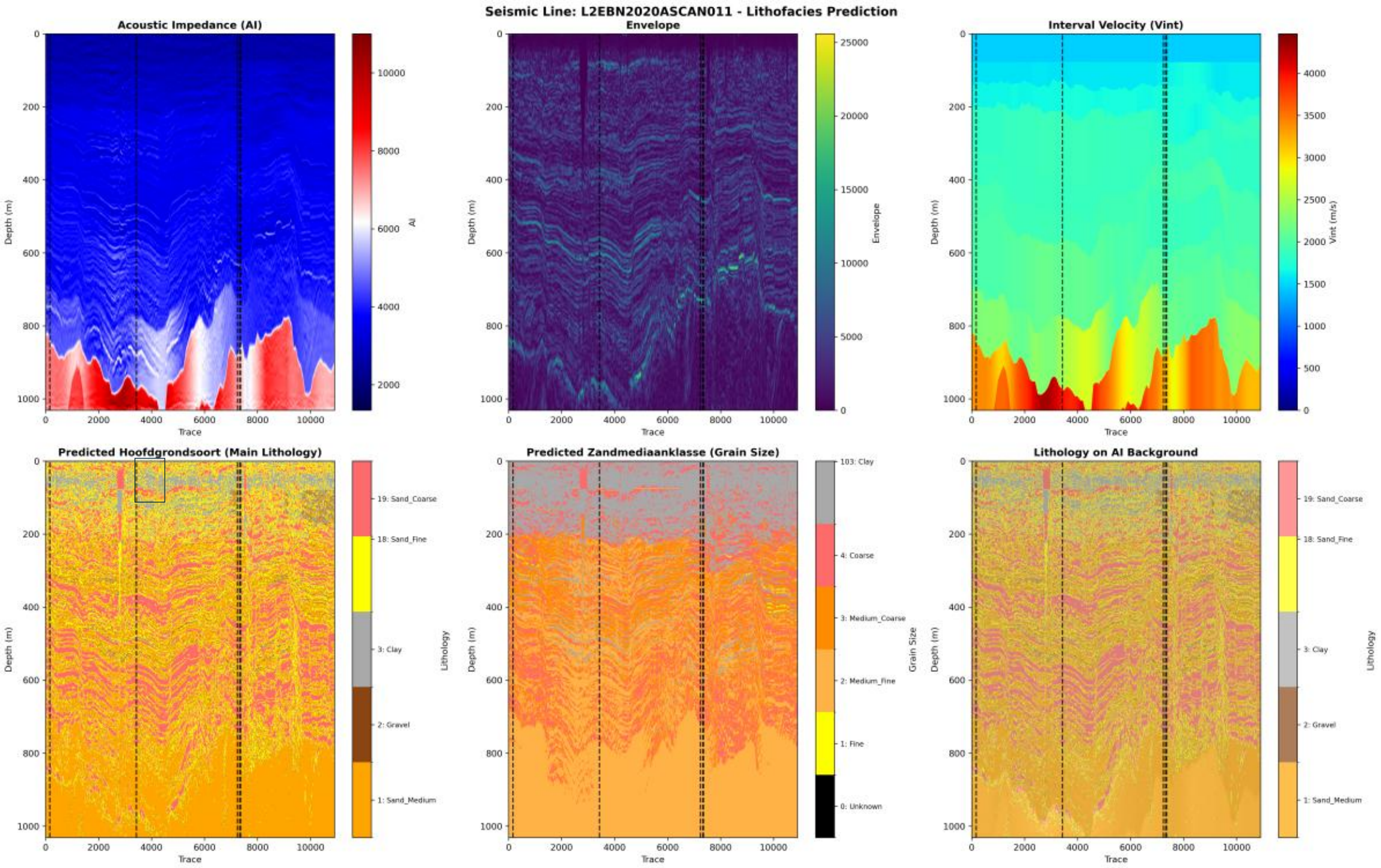

**Figure 13. Seis2log XGBoost input features and predictions on line L2EBN2020ASCAN011. Top row input features: acoustic impedance, amplitude envelope, interval P-wave velocity. Bottom row predictions: main lithology, grain size, main lithology overlay on acoustic impedance. Black box insert: see Figure 22 for zoom-in.**

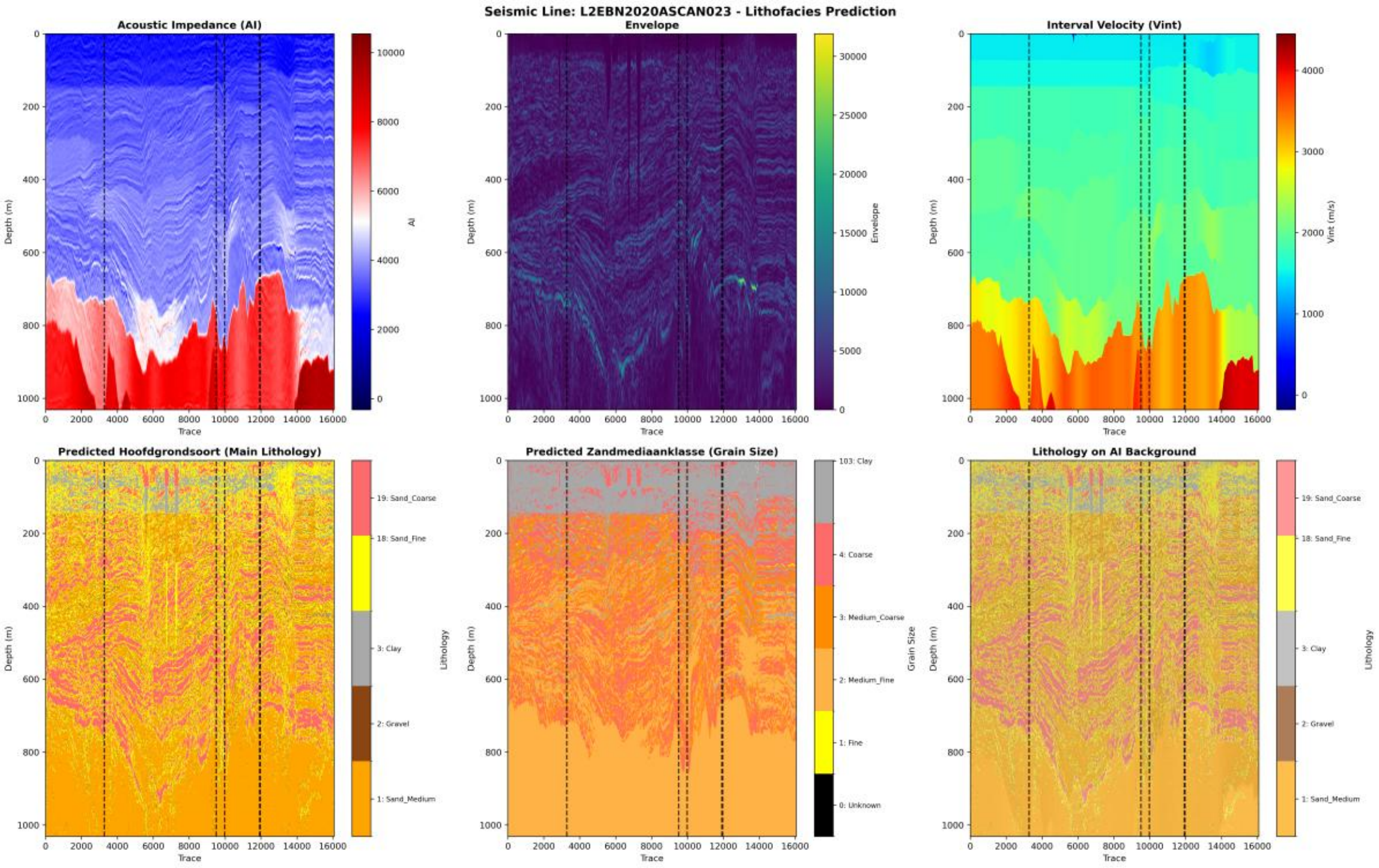

**Figure 14. Seis2log XGBoost input features and predictions on line L2EBN2020ASCAN023. Top row input features: acoustic impedance, amplitude envelope, interval P-wave velocity. Bottom row predictions: main lithology, grain size, main lithology overlay on acoustic impedance.**

## *4.4 Prediction Validation Against Well Lithology Logs*

### *4.4.1 Training Well Comparisons*

The model generally has more accuracy where the trained wells are located. On ASCAN011, the model was able to distinguish the transition between clays and coarse-sand in the shallow section between 60 to 100 m compared with multiple wells at the locations. Also on the same line, wells B31H0718 and B32C0497, the model has been able to account for the sand-clay alternation pattern through the 3rd WVP interval (200 to 280 m), and clay interbeds occur at roughly the proper depths. On ASCAN054 well B32C0495 gives an instructive comparison due to the following extension through the entire 3rd WVP with detailed lithology logging. The top part predicts the major intervals with clay and the sand dominated packages, including the thick sand of WVP-B below 210 m. However, the peat intervals at two locations (200 and 230m) do not receive the proper classification due to very limited training data, where the model predicts these to be sand or clay. On ASCAN050, wells B32C0520 and a few other wells, the model captures the clay dominance with interbedded sands at 130-180 m shown in the well logs where the thick clay and sand packages are correctly predicted to a certain degree. Well B32C0495 on DUGOU021, shows some of the most informative calibration in target aquifer interval. At this location, the predictions go at least through nearly the entire 3rd WVP, and the overall lithological structure, which in this case the sand-rich WVP-B, the interbedded WVP-A and the separating clay layer, are broadly reproduced.

### *4.4.2 Blind Well Comparisons*

Wells that are not used in training are a better test of the model’s predictive ability. On ASCAN011, a cluster of wells is present around traces 3100-3700, including multiple blind wells B38F0424,

B38F0524 and B38F0585 along with training wells.

At these blind locations, predictions capture the main lithological boundaries such as the sand dominated intervals and clay packages go at approximately the right depths (e.g., Fig. 22). This reasonable performance at blind wells within a dense well cluster implies that the model is not only memorizing well sequences in training data, but also responding to seismic attribute variations, at least where sufficient training data would be available to provide constraint on the results. On ASCAN028 well B32C024 extends down to a Quaternary comparison (85 - 150 m). This depth range lies partly in the zone where predictions are considered less reliable (above 80 m), but the deeper sections indicate more valuable information about how the prediction produces correct general alternation between sand and clay as shown in the well logs. On ASCAN050 and DUGOU021, the model performs reasonably for multiple blind wells of major sand-clay boundaries, although the detailed interbedding pattern within WVP-A interval is only partially captured.

Overall, predictions in the location of blind well locations retain broadly correct vertical trends and capture the major lithological boundaries, but are much less correct than with training wells, especially with thin beds and minority lithologies. Accuracy will be slightly lower at locations where training wells are far.

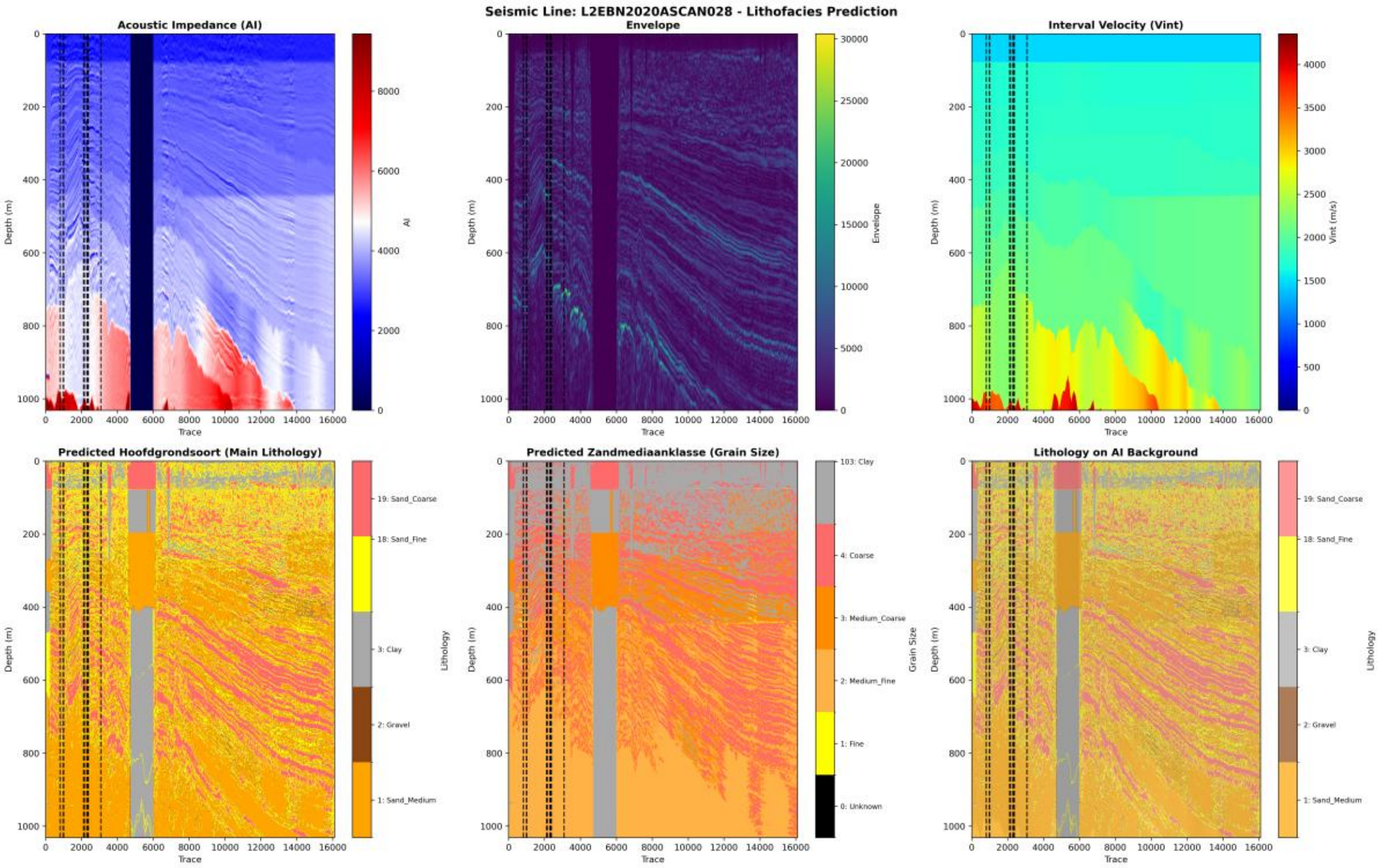

**Figure 15. Seis2log XGBoost input features and predictions on line L2EBN2020ASCAN028. Top row input features: acoustic impedance, amplitude envelope, interval P-wave velocity. Bottom row predictions: main lithology, grain size, main lithology overlay on acoustic impedance.**

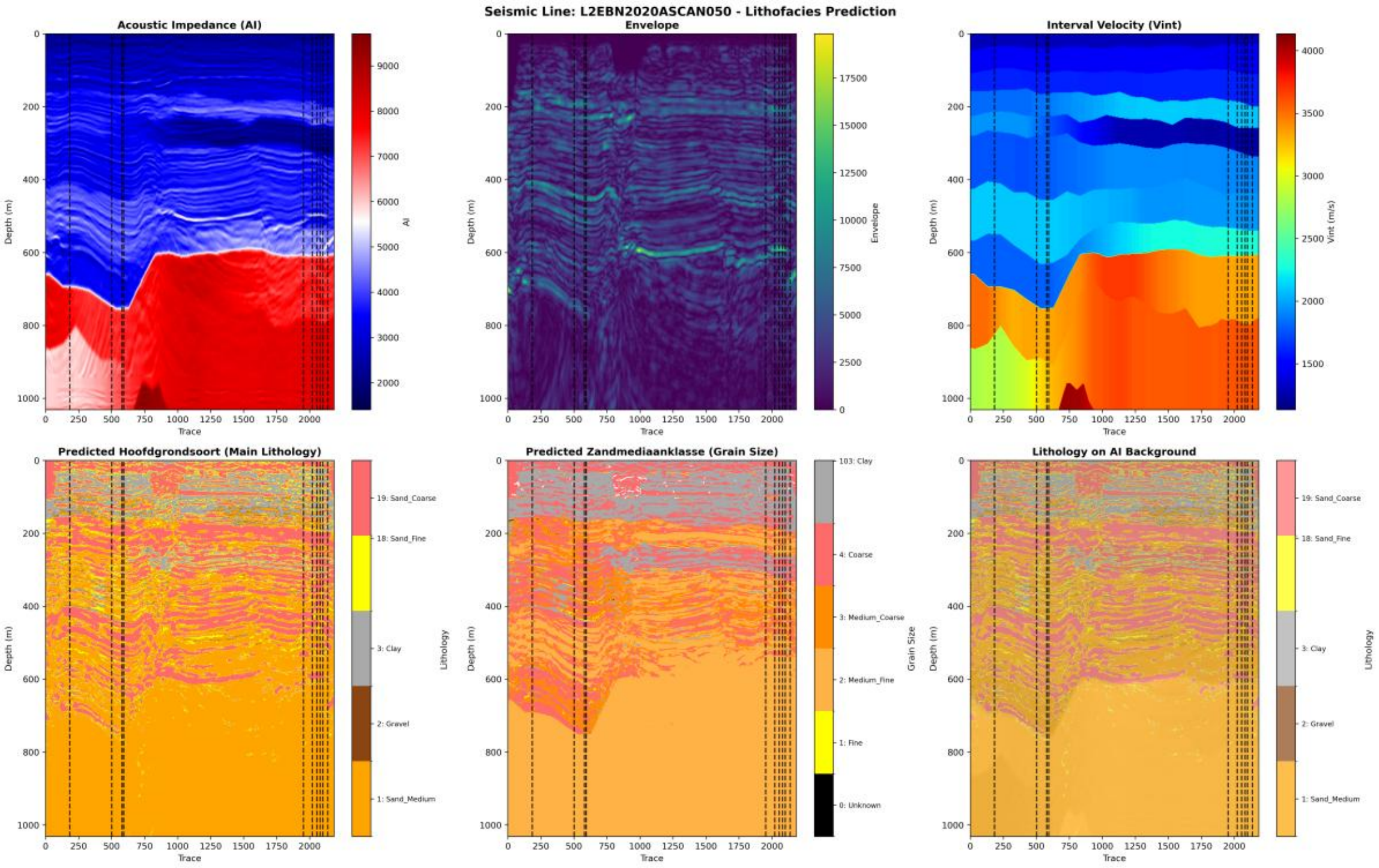

**Figure 16. Seis2log XGBoost input features and predictions on line L2EBN2020ASCAN050. Top row input features: acoustic impedance, amplitude envelope, interval P-wave velocity. Bottom row predictions: main lithology, grain size, main lithology overlay on acoustic impedance.**

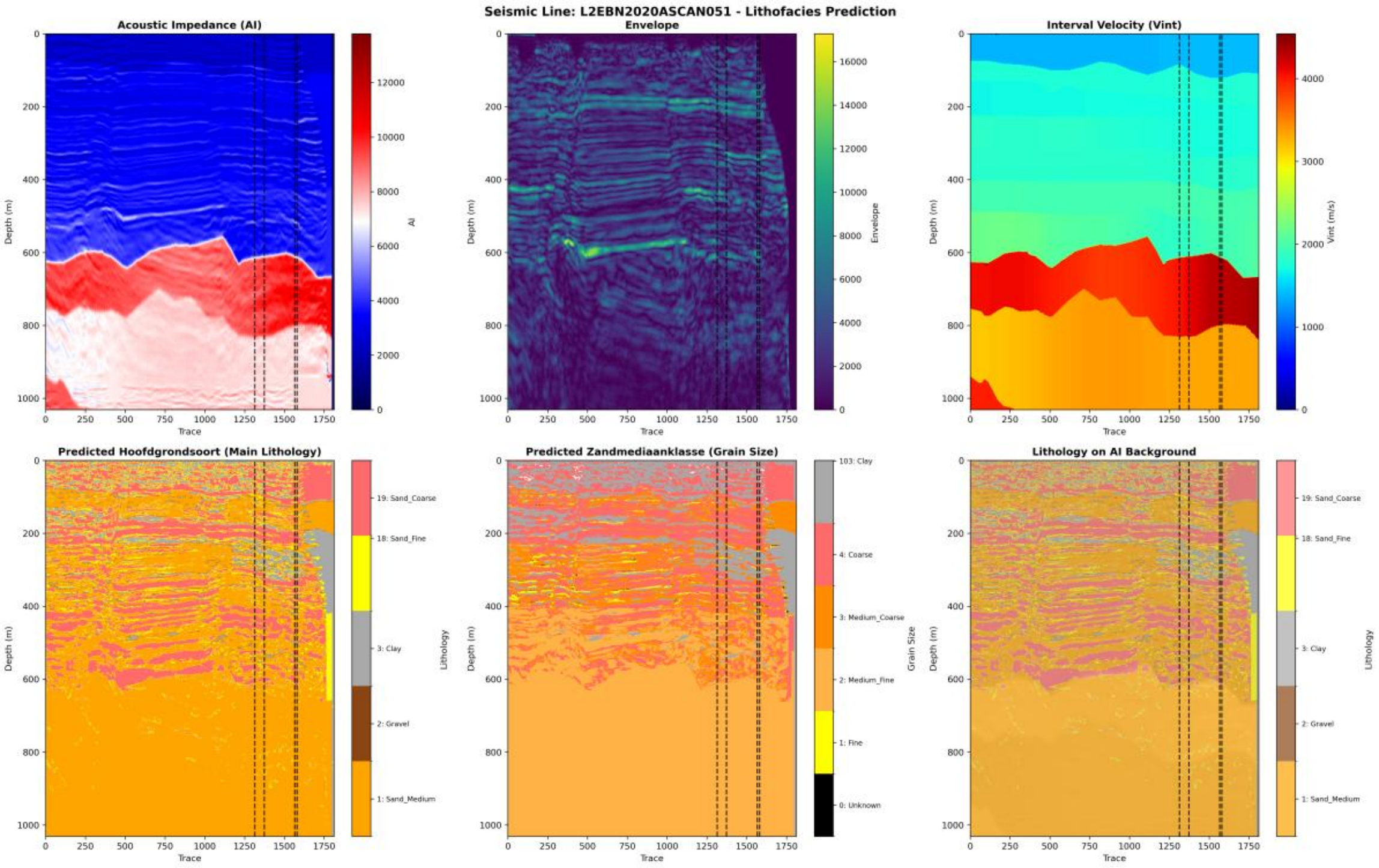

**Figure 17. Seis2log XGBoost input features and predictions on line L2EBN2020ASCAN051. Top row input features: acoustic impedance, amplitude envelope, interval P-wave velocity. Bottom row predictions: main lithology, grain size, main lithology overlay on acoustic impedance.**

### *4.5 Grain Size Predictions and Validation*

In a very general perspective, the grain size predictions have a trend of coarsening upwards across all the lines. The shallow part of the Quaternary section below 80 m is dominated by coarse and medium coarse predictions. The clay is predetermined as they are coming from the lithology prediction just to indicate the location of the clays within the sand grain size classifications. This vertical trend is broadly in agreement with the change from high-energy fluvial depositional environments to low-energy Pliocene marine conditions, although the vertical extent of the shallowest portion (60-80 m), at which coarse fluvial sands are predicted to be most dominant, shows more heterogeneity in the predictions than is apparent from the geology. On multiple lines, most visible in ASCAN011, the grain size transition follows the interpreted horizons to a large extent, with coarser grain size predicted above the Top Oosterhout horizon; and gradually decreasing grain size to an ultimately finer prediction below. Within the 3rd WVP interval, there is a slight but significant differentiation in the grain size predictions. Most notably on DUGOU21 and to a lesser extent ASCAN50, WVP-B interval shows more medium to medium coarse prediction, while the overlying WVP-A shows more variable grain size, which is consistent with the ACCEL-UTES interpretation that the delta front deposits are coarser and more uniform than the delta plain deposits. On ASCAN023, the data in the grain size section of well B32C0556 and well B32C0537 (blind wells) demonstrate that the fining downwards trend is reproduced independently of training data, although detailed grain size assignments carry considerable uncertainty.

At training well B38F0503 on ASCAN011 (200-280 m depth), there is a good agreement between the grain sizes predicted and the grain sizes logged, through the deeper portion of the well where medium sand and even fine sand are properly predicted. At blind well B31G0106 on ASCAN023 (140-240 m), there is good correlation especially in detecting the block of coarser sand around 180 to 200 m and the finer to medium-fine sands between the 170-180 m interval.

The grain size predictions are more uncertain than lithology predictions, with most misclassifications being between adjacent classes (Fine and Medium-Fine). Below 500-600 m, predictions become uniform, similar to the lithology prediction, reflecting the actual character of deep marine sands and at the same time considering the limited training data at that depth. The prediction should be interpreted as reflecting the approximate grain size regime rather than precise classification.

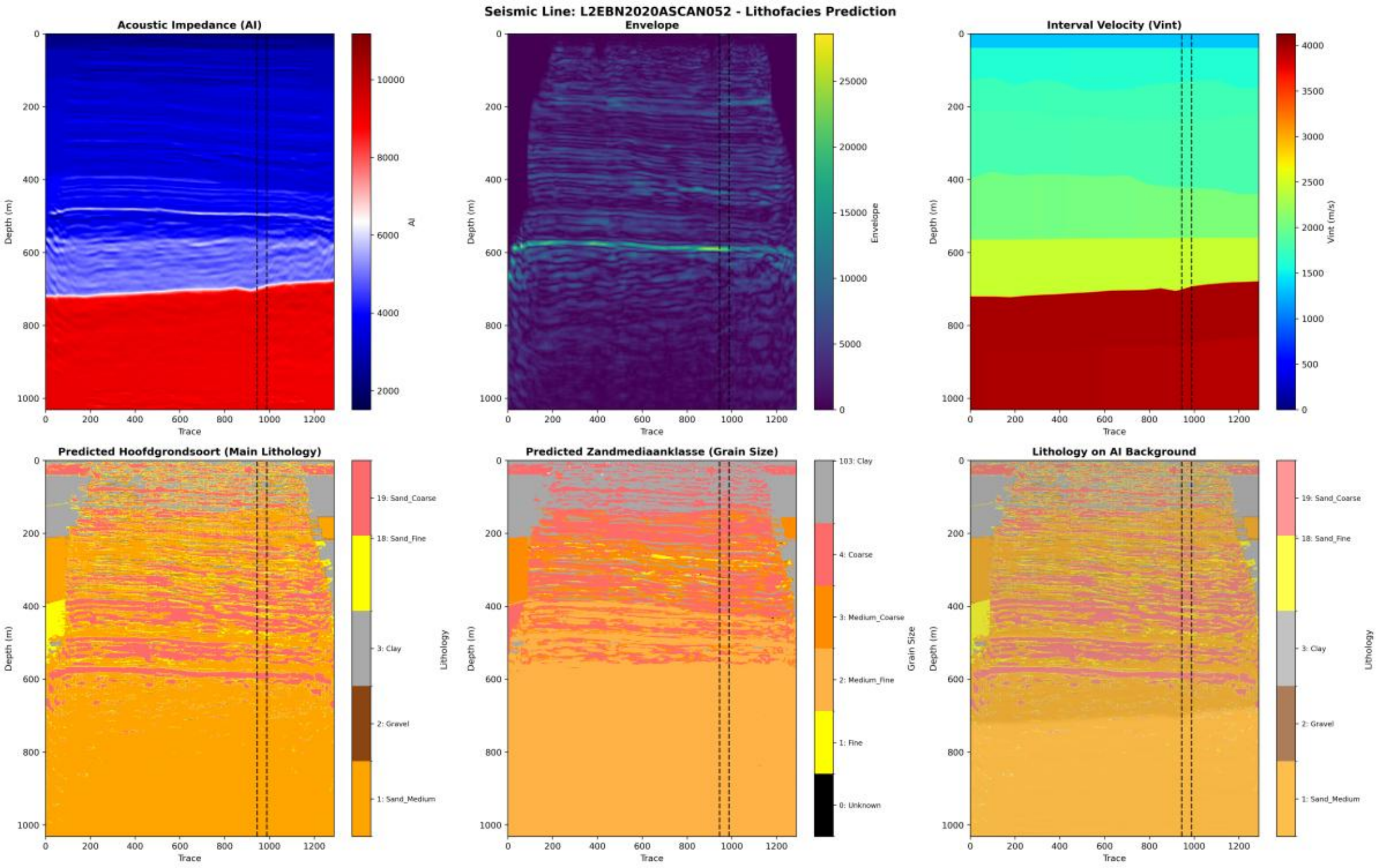

**Figure 18. Seis2log XGBoost input features and predictions on line L2EBN2020ASCAN052. Top row input features: acoustic impedance, amplitude envelope, interval P-wave velocity. Bottom row predictions: main lithology, grain size, main lithology overlay on acoustic impedance.**

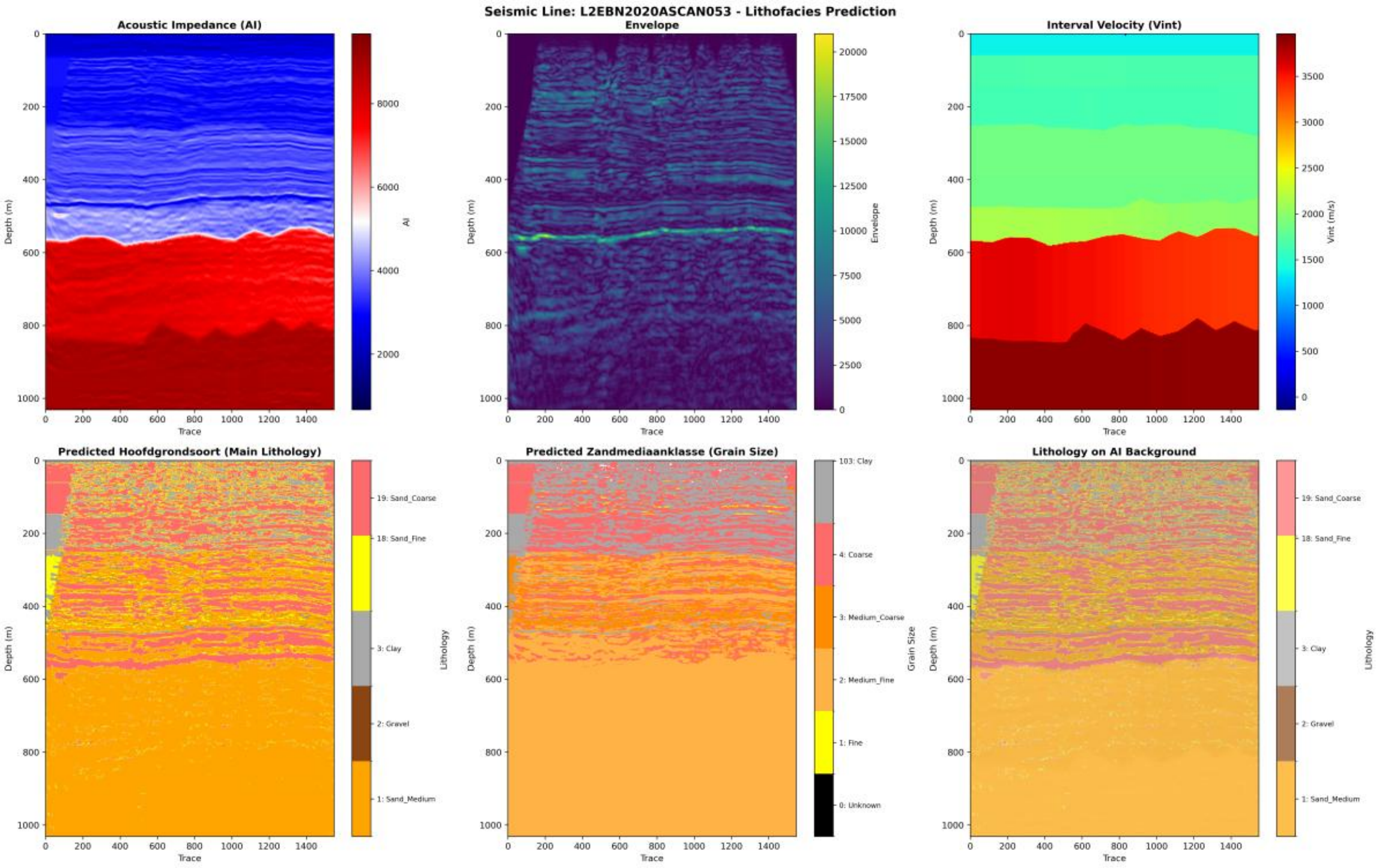

**Figure 19. Seis2log XGBoost input features and predictions on line L2EBN2020ASCAN053. Top row input features: acoustic impedance, amplitude envelope, interval P-wave velocity. Bottom row predictions: main lithology, grain size, main lithology overlay on acoustic impedance.**

# Discussion

## *5.1 Limitations and Insufficient Training Data*

One of the main limitations is the constraint on the availability of training data. A total of 18 shallow BRO boreholes penetrating the target interval were available for training of the model, assigned to 9 seismic lines in 42 well-line combinations to predict lithofacies along seismic sections that extend to approximately 1030 m in depth. The maximum borehole depth is about 280 meters, and most boreholes are considerably shallower. This causes two main issues. The one issue is the lack of spatial coverage in the boreholes, where they only sample a handful of places along the seismic lines, and the other one is the lack of depth coverage, so the training data don’t represent the acoustic properties or lithologies of the deeper subsurface. The shallow boreholes sample mostly the Quaternary continental deposits and the uppermost part of the Maassluis and Oosterhout formations. Acoustic impedance values in the training depth range between 2,000 - 7,000 (m/s)(g/cm3) and velocity 1,600-2,200 m/s, which is substantially lower than acoustic impedance values encountered below 500 m (AI greater than 7,000 (m/s)(g/cm3), velocity greater than 2,500 m/s). This problem of depth extrapolation is a well-known problem in machine learning applications to subsurface characterization. Meng et al. (2025) illustrated the fundamental issues of having limited well data in exploration areas for the deep learning model training, and the proposed pseudo-well construction as a means of augmenting sparse well datasets. Similarly, Zhao et al. (2021) indicated that the prediction of fluid and litho-facies from seismic data is typically constrained due to a lack of features, imbalanced datasets, and spatial limitations. The depth extrapolation issue is evident in the results, where Sand-Medium overwhelms all other classes below approximately 600 m for all seismic lines, displaying a default class behavior when the model encounters attribute combination outside the training range. Therefore predictions below the maximum borehole depth should be taken with caution. Most of the methodological choices that have been used in this study, inclusion of spatial coordinates, domain anchoring, class weighting and feature augmentation were intended to address these data limitations.

## *5.2 Methodological Choices and Their Effects*

### *5.2.1 Domain Anchoring and Data Augmentation*

A fundamental challenge in using well-trained models in seismic predictions is the domain shift between the two types of data. Borehole lithological descriptions are point measurements at 0.1 m vertical resolution, whereas seismic attributes represent spatially averaged properties over the seismic resolution cell. Even in cases where a borehole and a seismic trace sample represent the same lithology, their attribute values may differ systematically due to this scale difference. With only 18 boreholes across 42 well-line combinations, the limited spatial coverage of the training data increases the risk that the model learns location-specific patterns rather than generalization between seismic attributes and lithology.

The domain anchoring procedure helps overcome this by introducing 5,000 seismic samples into the training data set. Each sample is given a lithological label which is based on the closest match to the well training points. This exposes the model to the range of seismic attribute values present in the entire survey area, not just at borehole locations, which enables a statistics-based capability for predicting lithology throughout the entire seismic volume.

This approach has some conceptual similarities to the pseudo-well construction methodology of Meng et al. (2025), who employed geo-statistics-based methodologies to synthesize train data for CNN-based lithofacies prediction in sparse-well regions. Both approaches attempt to broaden the training domain in order to represent the prediction domain better, although the pseudo-well approach incorporates geological stratification constraints, which are not considered by the nearest neighbor anchoring approach used here. A similar approach was also used by Atkins et al. (2023) for the synthetic CPT, where they assigned multiple nearby seismic traces from multiple lines to the same well, thereby augmenting the data and enhancing the model to have better results. The outcome of the comparison is, hence, revealing that there is a need for anchoring to be able to generate geologically meaningful predictions.

One drawback of the nearest neighbor labeling process is the possibility of circular reasoning: if seismic points are labeled based on the proximity of well points in a feature space, in which distance is accumulated from XY-coordinates, then the labeling may indicate position in space rather than actual seismic attribute similarity. More complex domain adaptation methods could overcome this limitation in future research.

### *5.2.2 Class Weighting Strategy*

The SBB classification standard has a high level of complexity of lithological categories with subtle differences that cannot be fully accounted for by a machine learning model with limited seismic attributes and sparse borehole data. In order to make the classification problem tractable, the SBB classes were simplified into broader classes. The training data have a high degree of class imbalance (Sand-Medium makes up around 47% of samples; Sand-Coarse 23%, and Clay 22% and the minority classes (Sand-Fine, Gravel, Peat, Marl) of samples account less than 15% altogether). Class imbalance is a widespread issue of lithofacies classification.

The class weighting scheme used in the final model was designed with a special emphasis on the identification of clay layers due to their high practical interest in the present HT-ATES assessment study since they play a decisive role in controlling the hydraulic communication from top to bottom between aquifer units (Krstekanić et al. 2026). This weighting effectively led to more frequent recall of clay, as the more frequent Clay predictions in the shallow section. However, there is a trade-off in this application: being clay-sensitive means you need less precision and there are high false-positive rates for clay, with some samples of Sand-coarse and Sand-Medium mistakenly identified as clay. This holds especially true for the shallow 0 to 80 m, which was mostly identified as clay where we know from stratigraphic knowledge that it should be more Sand-Coarse. For the intended application, where missing a clay aquitard carries greater risk than falsely predicting one, this trade-off is considered acceptable.

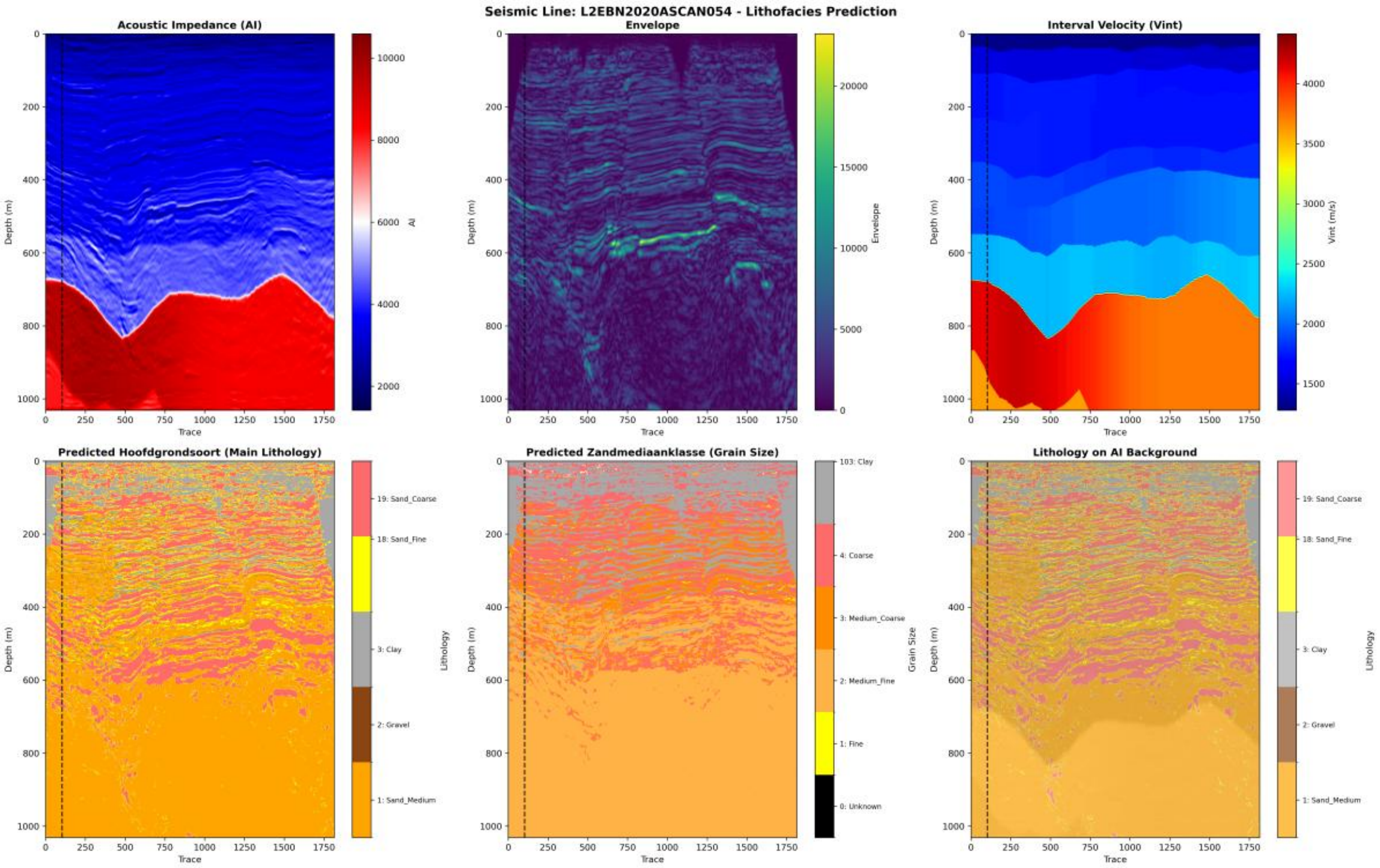

**Figure 20. Seis2log XGBoost input features and predictions on line L2EBN2020ASCAN054. Top row input features: acoustic impedance, amplitude envelope, interval P-wave velocity. Bottom row predictions: main lithology, grain size, main lithology overlay on acoustic impedance.**

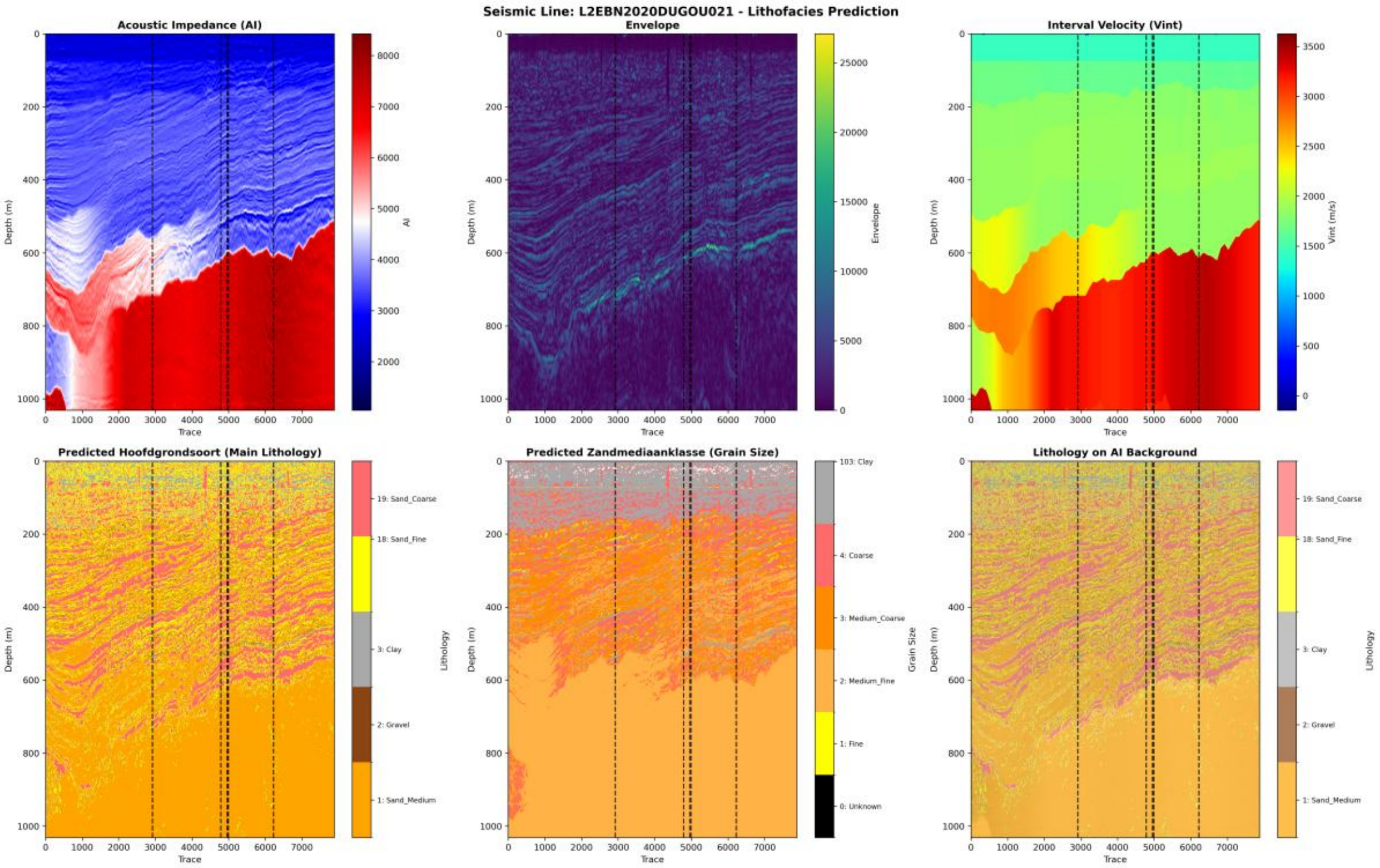

**Figure 21. Seis2log XGBoost input features and predictions on line L2EBN2020DUGOU021. Top row input features: acoustic impedance, amplitude envelope, interval P-wave velocity. Bottom row predictions: main lithology, grain size, main lithology overlay on acoustic impedance.**

## *5.3 Geological Plausibility*

### *5.3.1 Geological Validation of Predicted Lithofacies*

The predicted facies distributions in the uppermost part of the seismic sections (i.e., 0 - 80 m) should have predicted more coarse sand lithofacies compared to the borehole data (e.g., DINOloket; Matenco and Beekman, 2023) in the area due to the near-surface seismic artefacts. Below 80 m, where these artefacts are less significant, the predicted alternation between coarse sand and clay is overall consistent with middle Quaternary interbedded fluvial and marine sediments. Within the target interval of the 3rd WVP (i.e, at 185-280 m depth), Machine learning predictions are generally in good agreement with the observed stratigraphy and interpretations of the ACCEL-UTES project (Auzemery et al. 2025; Krstekanić et al. 2026). The two-fold character of the 3rd WVP aquifer is resolved by machine learning. The upper part (3rd VWP-A) displays alternating coarse-sand and clay predictions consistent with heterogeneous delta plain deposits, while the lower part is represented by laterally more continuous coarse and medium sand predictions consistent with high stand sand-rich delta front deposits. The clay layer separating the two sub-aquifers is not well resolved in the prediction along all seismic lines, indicating its lateral discontinuity. Whether this discontinuity is an indication of actual lateral variation, as suggested by the well-log correlation of Auzemery et al. (2025), who showed variable sand and clay thicknesses even between relatively nearby wells or could be prediction noise, remains uncertain. The shift to more Sand-Medium dominance below 300 m is in agreement with the Oosterhout Formation and Breda Subgroup marine sands. Between the approximate depth limits of 300 and 600 m, several lines (ASCAN023, DUGOU021) indicate alternating prediction bands that follow inclined seismic reflectors that represent the clinoform geometry of the prograding deltaic deposition in the upper Breda Subgroup and, locally, the deeper parts of the Oosterhout Formation described by Overeem et al. (2001) and Kuhlmann et al. (2006). The increasingly uniform lithology predictions below 600 m are most likely unrealistic, as the model, at these larger depths, is extrapolating too far beyond and below the limits of its training.

### *5.3.2 Implications for HT-ATES Assessment at Utrecht Science Park*

The lateral continuity, good connectivity and integrity of aquifers are of key importance for implementation of an HT-ATES system. Our machine learning-based predictions indicate lateral compartmentalisation by faults, of which the Zeist fault has the largest vertical offset of about 30-45 m at the level of the 3rd aquifer (Krstekanić et al., 2026). Such offset can inhibit hydraulic connectivity. The HT-ATES well pair should be located at a sufficient distance (i.e., larger than 500 m) from the observed faults to preserve aquifer integrity and prevent interaction between induced pressure changes and faults (Auzemery et al., 2025). In this favourable zone beneath the USP, machine learning predictions indicate local thin clay intercalations in the 3rd WVP-A sub-aquifer, which are of limited lateral extent and therefore not an inhibiting factor for aquifer connectivity. In the deeper parts of the aquifer, the 3rd WVP-B sub-aquifer, ML predicts generally continuous sand-dominated intervals, which provide favorable conditions for thermal storage.

The ML workflow does not take into account mineralogical parameters such as glauconite content, which the ACCEL-UTES reported as being a potential operational risk for HT-ATES. The rare well-log data show that the glauconite content is low in the USP area but increases in the deeper part of the basin and below WVP-B (Auzemery et al., 2025). Future developments of the workflow should include the integration of mineralogical indicators, in addition to lithological classification. The 2D seismic lines limit this assessment to only along-line prediction of lithofacies, or potentially mineralogical content, inhibiting assessment of true 3D aquifer connectivity.

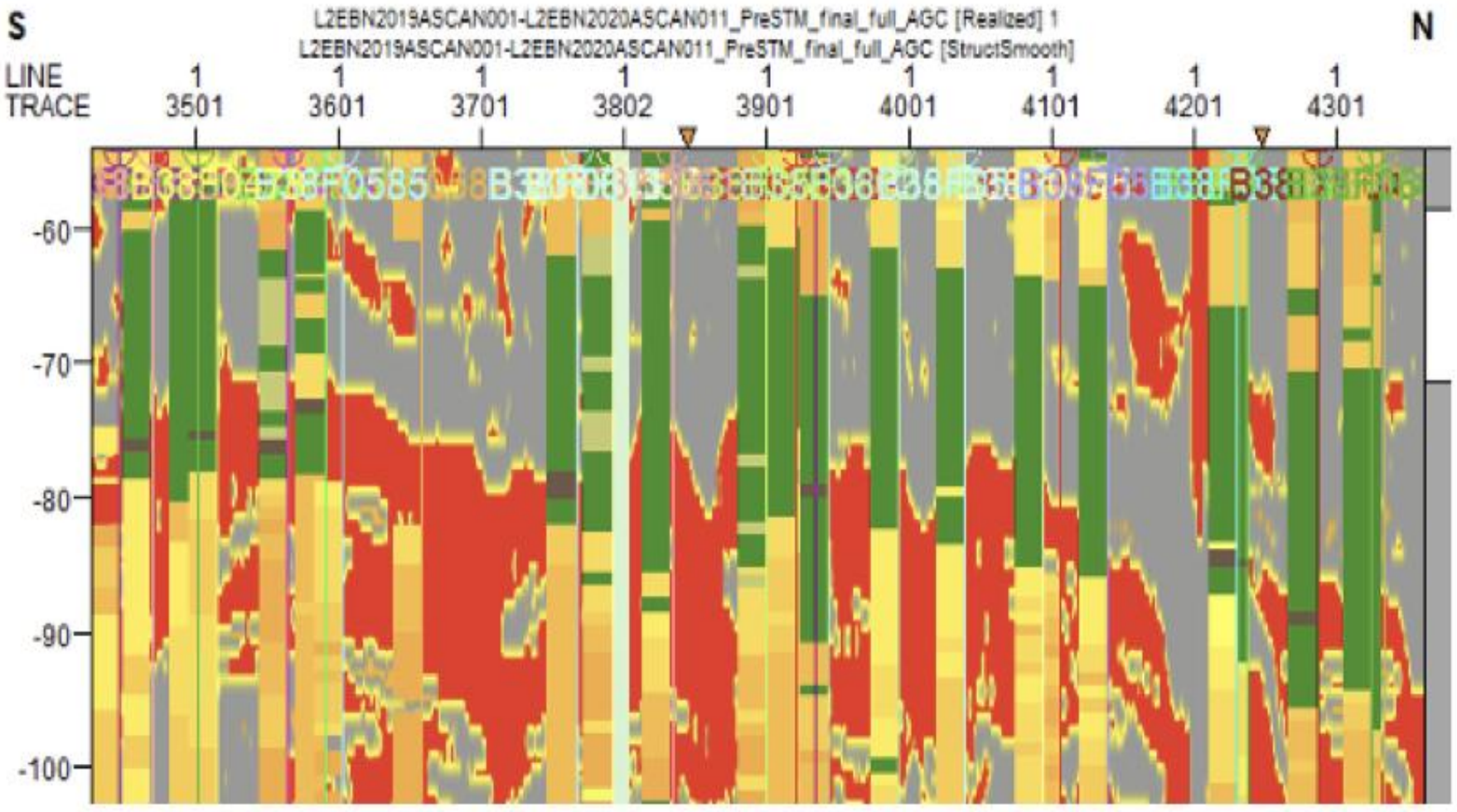

**Figure 22. Blind test of Seis2log XGBoost network. Prediction of main lithology on line L2EBN2020ASCAN011 (black box insert in Figure 13) versus inserted ground truth well lithologs as used in Log2log training. Color bars of Seis2log predictions and well lithologs ground truths differ: for Seis2log, grey = clay, red = coarse sand, orange = medium sand, yellow = fine sand. For well lithologs ground truths, green = clay, orange = coarse sand, yellow = medium sand, red = fine sand.**

# Conclusion

The key challenge of this study was not simply in applying machine learning to well logs and seismic data, but having it work under conditions that were not ideal. The situation is that we have only a few shallow boreholes with lithological description data, a faulted and geologically complex site, and a classification target whose relationship to seismic attributes is indirect and not completely unique, since different lithologies can produce a similar acoustic response. The results show that these challenges can be overcome with a carefully designed workflow, and that the predictions are geologically meaningful across all well logs and 2D seismic lines. The performance metrics, with log2log cross-validation accuracies of 0.624 and 0.891 and 0.673 for the well logs, 0.71 and 0.78 for seis2log lithology and grain size respectively, are solid considering that only 18 boreholes were available for training purposes and also given that the seismic attributes had to cover a large domain gap with borehole-scale observations. Also, this is a very important result, because we demonstrate in this paper that not only can Autogluon do a fast, fully automated ML model selection, it also managed to beat the current world leading score.

Interval velocity emerged as the most geologically informative seismic attribute in both classifiers, which is consistent with its known sensitivity to lithological contrasts and compaction in shallow sedimentary sequences. However, spatial coordinates dominated the overall feature importance in both classifiers. This reflects the limited training data and the geological setting of the USP area rather than a fundamental weakness of the approach, and it is one of the main reasons why domain anchoring and XY zeroing were essential components of the workflow. Together, these steps ensured that the model generalizes across the seismic volume rather than simply memorizing the spatial distribution of the training wells. The predicted facies distributions show a clear and interpretable geological pattern. WVP-B appears laterally continuous and sand-dominated across the study area, and as a result, we conclude that it is the main reservoir target for HT-ATES. WVP-A, by contrast, is heterogeneous, with clay interbeds that vary in thickness and lateral extent across the site, indicating the delta plain origin of this unit, and has direct consequences for thermal plume behavior and recovery efficiency. Perhaps the most geologically significant finding is the structural imprint of the Zeist Fault on the predicted facies. The hanging-wall thickening of WVP-A and asymmetric facies distribution across the fault were successfully recovered by the model without fault geometry being an explicit input, supporting the interpretation of syn-kinematic sedimentation during Pliocene-Pleistocene normal faulting.

For HT-ATES development at Utrecht Science Park, these findings point towards WVP-B as the target of choice, with well pairs confined to the same fault block to avoid hydraulic disconnection. The heterogeneity of WVP-A therefore becomes a secondary consideration, not as a primary thermal storage target, but rather for monitoring purposes. Below about 600 m, predictions are extrapolations beyond the range of calibrated measurements within the training data and should not be used for subsurface characterization without additional borehole control.
The limitations of this study are well defined and can be addressed. Deeper boreholes from the proposed ACCEL-UTES monitoring program will directly extend the depth range of the model. Three-dimensional seismic coverage would allow true volumetric prediction rather than interpolation between 2D lines. Future work should also explore machine learning architectures that process seismic data as images rather than isolated point samples, such as convolutional neural networks, which can learn directly from the lateral continuity and geometry of seismic reflectors. This would likely reduce the reliance on spatial coordinates for geological position, which was one of the significant methodological limitations of the current workflow. The most effective possible future enhancements include deeper lithological data from planned ACCEL-UTES monitoring well, including all shallow wells, 3D seismic coverage, CNN architectures with transfer learning and integration of mineralogical indicators.

## Acknowledgment

We thank the ACCEL-UTES project at Utrecht University and TNO for making the seismic data, well log data sets and geological framework available to this study, as well as NLOG and the BRO/DINOloket database for making subsurface data available for public access.